\documentclass[11pt,a4paper]{article}
\usepackage[T1]{fontenc}
\usepackage{lmodern}
\usepackage{amsmath,amssymb,amsthm,mathtools}
\usepackage[margin=25mm]{geometry}
\usepackage[expansion=false]{microtype}
\usepackage{booktabs,tabularx,array,enumitem}
\usepackage[dvipsnames]{xcolor}
\usepackage{xspace}
\usepackage[font=small,labelfont=bf]{caption}
\usepackage{tikz}
\usetikzlibrary{arrows.meta}
\usepackage[colorlinks=true,linkcolor=MidnightBlue,citecolor=MidnightBlue,urlcolor=MidnightBlue]{hyperref}
\usepackage[nameinlink,noabbrev]{cleveref}

\setlist{itemsep=1pt,topsep=2pt}
\numberwithin{equation}{section}

\newcommand{\C}{\mathbb C}\newcommand{\R}{\mathbb R}\newcommand{\Z}{\mathbb Z}\newcommand{\PP}{\mathbb P}
\newcommand{\cO}{\mathcal O}\newcommand{\cN}{\mathcal N}\newcommand{\cW}{\mathcal W}
\newcommand{\dd}{\mathrm d}
\newcommand{\Ext}{\operatorname{Ext}}\newcommand{\Hom}{\operatorname{Hom}}\newcommand{\Tot}{\operatorname{Tot}}
\newcommand{\sgn}{\operatorname{sign}}
\newcommand{\Stab}{\operatorname{Stab}}\newcommand{\Cone}{\operatorname{Cone}}
\newcommand{\tq}{\widetilde q}\newcommand{\hS}{\widehat S}\newcommand{\tQ}{\widetilde Q}
\newcommand{\Ds}{\mathsf D}

\hypersetup{pdftitle={Framed quivers from compact D6-branes and their mirrors},pdfauthor={Ond\v{r}ej Hul\'ik}}

\title{\bfseries Framed quivers from compact D6-branes\\ and their mirrors}
\author{Ond\v{r}ej Hul\'ik$^{a,b}$\\[6pt]
{\small\normalfont $^a$Institute for Mathematics, Ruprecht-Karls-Universit\"at Heidelberg,}\\
{\small\normalfont 69120 Heidelberg, Germany}\\
{\small\normalfont $^b$Department of Theoretical Physics and Astrophysics, Faculty of Science, Masaryk University,}\\
{\small\normalfont Kotl\'a\v{r}sk\'a 2, Brno, Czechia}\\[6pt]
{\small\normalfont\href{mailto:ondra.hulik@gmail.com}{\texttt{ondra.hulik@gmail.com}}}}
\date{\today}

\begin{document}
\maketitle

\begin{abstract}
We study D2-brane probes of local Calabi--Yau threefolds whose circle reduction gives D6-branes wrapping compact curves in a Du Val surface. For a single D6-brane on the exceptional curve of the resolved $A_1$ surface, we argue that the naive quiver description fails because the fractional open strings contain a morphism of degree zero, and that recombination removes it together with an extra flavor direction. We realize this mechanism in a framed $U(1)\times U(2)$ gauged linear sigma model, which reproduces the mobile conifold geometry and extends classically to compact curves of $A_n$ surfaces, where reproducing the exchanged geometry requires an additional monopole superpotential, which we propose for $A_2$ and for curves at the ends of the $A_n$ chain. We then use the exchange of the two circles of the toric fibration, the M-theory origin of three-dimensional mirror symmetry, to relate the framed theory to the probe of a second circle reduction of the conifold. We argue that the two theories are mirror, and show that their squashed-sphere partition functions agree up to a background contact phase. Finally, we apply the circle exchange to compact $A_n$ cycles, and show that coincident D6 stacks reconstruct a toric partial blowdown, while the framed theory acquires additional classical vacua.
\end{abstract}

\tableofcontents

\section{Introduction and summary}
\label{sec:intro}

M2-branes probing Calabi--Yau geometries, and their reductions to D2-branes in type IIA, provide a concrete way of relating geometry to three-dimensional gauge dynamics. An interesting family of examples is given by M2-branes on $X_3\times\C_w$, where $X_3$ is a local toric Calabi--Yau threefold with a circle action whose K\"ahler quotients are Du Val surfaces, and the flat factor $\C_w$ completes the transverse space of the M2. Reducing along the circle turns the M2 into a D2-brane probing the Du Val surface times $\C_w\times\R$. The fixed loci of the circle action become D6-branes, which give flavor to the three-dimensional theory on the D2, while the RR two-form flux gives Chern--Simons couplings~\cite{Aga,BCC1,BCC2,Jafferis,CDS}.
 In this paper we are interested in the inverse problem, namely in recovering the M2 geometry from the reduced data: the Du Val surface, the multiplicities $(N,F)$ of D6-branes on compact and non-compact curves, and the average flux levels $k$. The D6 content fixes the jumps of the K\"ahler slopes through the intersection vector $C_{\mathfrak g}N-F$, with $C_{\mathfrak g}$ the Cartan matrix, while the average slopes supply independent data.

So far, D6-branes in such reductions have mostly been treated when they wrap non-compact cycles. The simplest test with a compact D6 is the resolved conifold. Reducing along the circle that rotates its two fiber coordinates oppositely gives $Y=\Tot\cO_{\PP^1}(-2)$, with one D6 on the exceptional curve $C$ at $r=0$. Since $C^2=-2$, the geometric slope jump is two. On the other hand, the fractional D2 has one flavor arrow into its D4 node and two out of its anti-D4 node, and treating these arrows as three ordinary chirals gives a jump of one. As we will see, the resolution of this mismatch lies in the same open-string calculation, which also produces a morphism $\varepsilon$ of degree zero. Its composition with the recombination class $q$ removes the extra flavor direction.

This leads us to a unitary framed model in which the extra flavor direction is removed by a gauge symmetry; the subgroup used in the holomorphic quotient is the stabilizer of the framing vector. The resulting model can then be tested against a different circle reduction of the conifold, in which the probe is an abelian gauge theory with two flavor pairs.

\subsection*{Summary of results}
Let us now summarize our main results.
\begin{enumerate}
\item We show that the fractional flavor complex and its recombination identify the physical mobile flavor pair, and that the degree-zero symmetry leaves the fractional superpotential invariant off shell (\cref{sec:problem}).
\item For one D6 we construct the framed $U(1)\times U(2)$ model, which realizes this symmetry and gives the classical resolved-$A_1$ Higgs quotient at $\sigma=0$ and positive FI parameter. The framed one-loop calculation, together with the abelian mobile monopole relation, recovers the slope and the small resolution of the conifold. The classical construction extends to a D6 on any compact curve of an $A_n$ surface. For $A_2$ we propose a monopole superpotential, coupling the relative position of the two neighbors to a diagonal monopole, with which it reproduces both the suspended pinch point and the sphere partition function of the three-flavor probe of \cref{sec:ademirror}. We interpret this coupling as a change of frame in the sense of~\cite{CollinucciWebs}. The same coupling works for the chiral ring of either curve at the end of the $A_n$ chain, while interior curves remain open, with a pattern of missing operators that suggests an s-rule type obstruction (\cref{sec:framed}).
\item We show that the framed model and the second conifold probe have the same mass-refined $S^3_b$ partition function, up to a background contact phase. On the framed side the $SU(2)$ sector confines before a one-flavor abelian transform, while on the side of the second probe the two flipped pairs give the same integral by Fourier convolution. The two probes come from the two circles of the toric fibration, which are exchanged by the T--S--T chain of the five-brane web. This is the M-theory mechanism behind three-dimensional mirror symmetry, and in this sense the second probe is the mirror of the framed theory: FI parameters map to real masses, and the dressed monopoles of one description become elementary fields of the other (\cref{sec:twocircles,sec:mirror}).
\item In the aligned toric $A_n$ setting, the circle exchange gives a charge rule for the D6 sources of the exchanged reduction. We apply it to two $A_2$ charge patterns, complete one of them torically, and distinguish this geometric map from the boundary problem for the fractional probes (\cref{sec:ademirror}).
\item For coincident stacks, the mobile toric dictionary identifies a partial blowdown. However, the same framed construction has additional classical vacua at zero background mass for every $N\ge2$ (\cref{sec:SUNk,sec:vacua}).
\end{enumerate}

\subsection*{Relation to previous work}
Our setup is closest to that of Benini, Closset and Cremonesi, who derived probe theories for D6-branes on non-compact divisors through the tip~\cite{BCC1} and explicitly left aside reductions in which the circle degenerates elsewhere. Their wrapped D6-branes~\cite{BCC2} are on compact four-cycles, where they act as gauge nodes. D6-branes containing an exceptional curve are not considered by Jafferis~\cite{Jafferis} or Aganagic~\cite{Aga}, while Closset, Del Zotto and Saxena~\cite{CDS} do have D6-branes on compact curves, but in the context of 5d engineering and without a D2 probe.

From B-model calculations we know that $\Ext^0$ and $\Ext^3$ between distinct branes signal tachyons, and must vanish for a quiver description~\cite{AspinwallMelnikov,HerzogKarp}. The degree-zero morphism we encounter later, between a fractional constituent of the D2 and the D6, is such a class, and we speculate about its meaning. Framed quivers over the same fractional branes, with D4/D6 framing objects, also appear in the study of perverse coherent sheaves and cohomological Hall algebras~\cite{RSYZ,ButsonRapcak}. In the examples considered there, the framing divisors meet $C$ in a point, whereas here the D6 contains $C$; we leave a comparison with the degree-zero class studied here for future work (\cref{sec:open}).

The brane-web part of the paper (\cref{sec:twocircles,sec:mirror,sec:ademirror}) uses the M-theory/IIB correspondence for toric threefolds~\cite{LeungVafa,AHK}, Hanany--Witten configurations~\cite{HananyWitten,dBHOOY,dBHOY}, and the M-theory origin of three-dimensional mirror symmetry~\cite{PorratiZaffaroni,GukovTong}, which is also how we interpret the relation between our two probes. The same T--S--T chains were used for D2-branes probing D6-branes with T-brane data in~\cite{CGSV,CGV}, and D2-branes probing non-toric threefolds were studied in~\cite{CMV}, through monopole superpotentials of the type we also encounter in \cref{sec:framedAn}. Finally, asymmetric D6 framings also appear in gauge origami on the conifold times $\C$~\cite{KimuraNoshita}, flavors that become massless where a $2\times2$ matrix drops rank, as our $Q$ doublet does, appear for D7-branes on Weil divisors in~\cite{CFV}, and the $\hS_1$--D6 sector is the codimension-two setting of vortices in~\cite{HananyTong}.

\section{Circle reduction and the conifold}
\label{sec:setup}

In this section we review the setup of the circle reduction, with the resolved conifold as our main running example, and collect the three-dimensional geometric data that the probe field theory has to reproduce.

\subsection{Circle reduction and K\"ahler slopes}
\label{sec:circle}
Let $X$ be K\"ahler with a circle action generated by $K$, $\iota_K\omega=-\dd r$. The fixed-level quotients $Y(r)=r^{-1}(r)/U(1)$ then form the IIA geometry over $\R_r$, and the KK connection $\eta$ is the RR potential $C_1$. Closedness of $\omega$ gives $\partial_r[\omega_r]=[\dd\eta]$, so that for a compact curve $C_a$ the period $t_a(r)=\frac1{2\pi}\int_{C_a}\omega_r$ is piecewise linear, with slope equal to the RR flux $n_a=\frac1{2\pi}\int_{C_a}F_2$. A smooth codimension-four fixed locus with normal weights $(+1,-1)$ is a single D6.

\paragraph{Slope jumps.} Let us normalize $\dd F_2=2\pi\delta_{\mathrm{D6}}$ and let the D6 wrap $\Sigma\times\C_w$ at $r=0$. Applying Stokes to $C_a\times[r_-,r_+]$ gives
\begin{equation}\label{eq:jump}
n_a(r_+)-n_a(r_-)=-\,C_a\cdot\Sigma .
\end{equation}
With $[\Sigma]=\sum_jN_j[C_j]+\sum_jF_j[\gamma_j]$, $C_i\cdot C_j=-C_{ij}$ and $C_i\cdot\gamma_j=\delta_{ij}$, this becomes
\begin{equation}\label{eq:jumpNF}
\Delta n_i=(C\cdot N-F)_i .
\end{equation}
Since the jump is a second derivative of $t_a(r)$, its sign is not a convention; a toric check of \eqref{eq:jumpNF} for the reductions considered here is given in \cref{app:polytope}. The average slopes $k_i=\frac12(n_{i,+}+n_{i,-})$, on the other hand, are not fixed by $(N,F)$: they are the \emph{pre-shifted Chern--Simons levels}, and they distinguish geometries with identical D6 content.

\subsection{The resolved conifold}
\label{sec:conifoldred}
\begin{figure}[htbp]
\centering
\begin{tikzpicture}[>=Stealth,font=\small,scale=0.8]
\draw[->] (-3,0) -- (3.2,0) node[right] {$r$};
\draw[->] (0,-0.2) -- (0,3.6) node[above] {$t_C(r)$};
\draw[densely dotted] (0,1) -- (-2.6,1) node[left] {$\zeta$};
\draw[thick,MidnightBlue] (-2.3,3.3) -- (0,1) -- (2.3,3.3)
  node[right] {geometry: jump $2$};
\draw[thick,dashed,BrickRed] (-2.3,2.15) -- (0,1) -- (2.3,2.15)
  node[right] {three ordinary chirals: jump $1$};
\fill (0,0) circle (1.6pt) node[below=2pt] {D6 at $r=0$};
\end{tikzpicture}
\caption{Area of the exceptional curve in frame (a), \eqref{eq:tconifold}. Across the D6 on $C$ the slope jumps by $-C\cdot C=2$, whereas treating $P,Q_1,Q_2$ as three ordinary chirals gives a jump of one (\cref{sec:fail}). }
\label{fig:slope}
\end{figure}
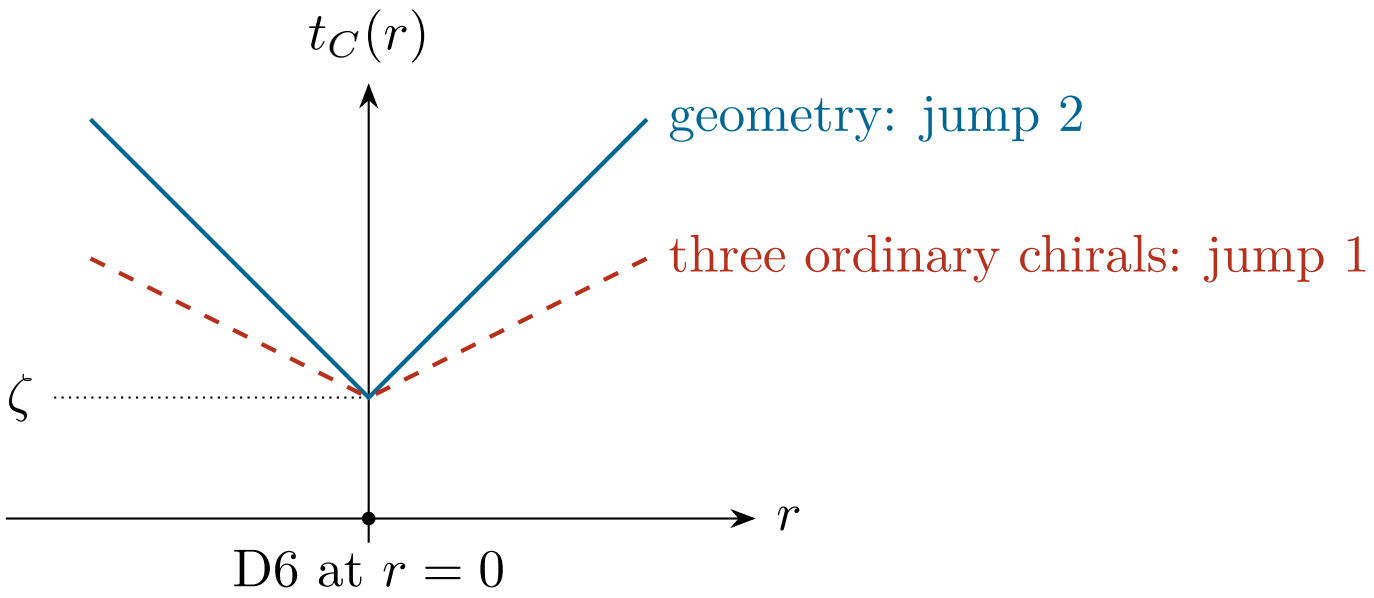

For the resolved conifold, let $X_3$ have homogeneous coordinates $(z_1,z_2,u,v)$, gauge charges $(1,1,-1,-1)$ and D-term $|z|^2-|u|^2-|v|^2=\zeta$, and take the circle $U(1)_M$ with weights $(0,0,1,-1)$ and moment map $r=|u|^2-|v|^2$.
\begin{itemize}
\item The invariant $e=uv$ is a section of $\cO(-2)$, so the quotient is $Y$ with coordinates $(z_1,e,z_2)$ of charges $(1,-2,1)$.
\item At $e=0$ one finds $|z|^2=\zeta+|r|$, so that
\begin{equation}\label{eq:tconifold}
t_C(r)=\zeta+|r| .
\end{equation}
\item For $\zeta>0$ the fixed locus is $u=v=0$, i.e.\ the curve $C$ with weights $(+1,-1)$, which gives one D6 on $C$. The jump $2=-C\cdot C$ agrees with \eqref{eq:jump} (\cref{fig:slope}).
\item For $\zeta<0$ the fixed locus consists of the two points $z=0$, $u=0$ or $v=0$, and there is no D6 on $C$. At $\zeta=0$ the fixed locus is the tip.
\end{itemize}
Appending $\C_w$, the M2 transverse space is $X_3\times\C_w$ (holonomy $SU(3)\subset SU(4)$, 3d $\cN=2$), and the D6 wraps $C\times\C_w$; we will call this reduction frame (a). The conifold has a second useful circle, of weights $(0,1,0,-1)$, whose reduction, frame (b), has two D6-branes on non-compact curves and no compact D6; we relate the two frames in \cref{sec:twocircles}.

\subsection{Three-dimensional \texorpdfstring{$\cN=2$}{N=2} data}
\label{sec:N2}
We use 3d $\cN=2$ language throughout. For abelian gauge factors $a$ and chirals $I$ of charges $\rho_I^a$:
\begin{itemize}
\item the real mass is $M_I=\sum_a\rho_I^a\sigma_a+m_I$, where $\sigma_a$ are the vector-multiplet scalars and $m_I$ background flavor masses;
\item the vacuum equations are $\sum_I\rho_I^a|q_I|^2=\zeta_a+\frac1{2\pi}\sum_bk_{ab}\sigma_b$, $M_Iq_I=0$, and $\partial_IW=0$.
\end{itemize}
The Chern--Simons term is $\frac1{4\pi}k_{ab}A_a\wedge\dd A_b$, and gauge invariance (the parity anomaly) requires
\begin{equation}\label{eq:parity}
k_{ab}+\tfrac12\sum_I\rho_I^a\rho_I^b\in\Z .
\end{equation}
From now on we set $2\pi=1$ in D-term equations. Integrating out a chiral of real mass $M_I$ shifts, at one loop and exactly, the effective level by $\frac12\rho_I^a\rho_I^b\sgn M_I$ and the effective FI parameter by $\frac12\rho_I^a|M_I|$~\cite{ISCS}:
\begin{equation}\label{eq:zetaeff}
\zeta_a^{\mathrm{eff}}(\sigma)=\zeta_a+\sum_bk_{ab}\sigma_b+\tfrac12\sum_I\rho_I^a|M_I| .
\end{equation}
It is the $\cN=2$ completion $\frac{k}{2\pi}\sigma D$ of a Chern--Simons term that makes the FI parameter depend on $\sigma$. Similarly, a bare monopole $V_m$ of magnetic charge $m$ carries electric charge~\cite{BKW,BCC2}
\begin{equation}\label{eq:moncharge}
q_a(V_m)=-\sum_bk_{ab}m_b-\tfrac12\sum_I\rho_I^a\Big|\sum_b\rho_I^bm_b\Big| .
\end{equation}
Vector multiplets of a non-abelian group contribute in pairs $\pm\alpha$, which cancel in \eqref{eq:zetaeff}, in the effective levels and in \eqref{eq:moncharge}.

\paragraph{D2--D6 and the monopole formula.} The D6-branes of \cref{sec:circle,sec:conifoldred} extend the probe theory by flavor nodes, and the M-theory circle fibration is then encoded in monopole operators. To see how, let us first recall the flat-space case. One D2 with $N_f$ D6-branes in flat space is $\cN=4$ SQED with $N_f$ flavors, $W=\sum_a\tQ_a(\Phi-m_{\C,a})Q_a$, and its Coulomb branch obeys the one-loop exact relation~\cite{AHISS,BKW,BFN}
\begin{equation}\label{eq:SQEDrel}
V_+V_-=\prod_{a=1}^{N_f}(\Phi-m_{\C,a}),
\end{equation}
the holomorphic form of multi-Taub--NUT~\cite{IS}. In our setting, by contrast, the complex direction transverse to the D6 is not the vector-multiplet scalar $\Phi$ but a holomorphic coordinate $e$ along the Higgs branch, the flavor coupling is $e\,\tQ Q$ and \eqref{eq:SQEDrel} holds with $e$ instead of $\Phi$~\cite{BCC1}. 

\subsection{Fractional branes on the \texorpdfstring{$A_1$}{A1} surface}
\label{sec:orbifold}
\begin{figure}[htbp]
\centering
\begin{tikzpicture}[>=Stealth,font=\small,
  gauge/.style={circle,draw,thick,minimum size=11mm,inner sep=1pt}]
\node[gauge] (n0) at (0,0) {$U(1)_0$};
\node[gauge] (n1) at (7,0) {$U(1)_1$};
\draw[->] (n0) to[bend left=44] node[above] {$q_1=z_2,\quad \tq_2=z_1$} (n1);
\draw[->] (n0) to[bend left=18] (n1);
\draw[->] (n1) to[bend left=44] node[below] {$\tq_1=e\,z_1,\quad q_2=e\,z_2$} (n0);
\draw[->] (n1) to[bend left=18] (n0);
\draw[->] (n0) to[out=150,in=210,looseness=6] node[left] {$\phi_0$} (n0);
\draw[->] (n1) to[out=30,in=-30,looseness=6] node[right] {$\phi_1$} (n1);
\node[align=center] at (-0.9,-2.05) {$S_0=i_*\cO_C(-1)[1]$\\ anti-D4,\ $\zeta_0=-\zeta$};
\node[align=center] at (7.9,-2.05) {$S_1=i_*\cO_C$\\ D4,\ $\zeta_1=\zeta$};
\node at (3.5,-3.1) {$W_{A_1}=(\phi_0-\phi_1)(q_1\tq_1-\tq_2q_2)$};
\end{tikzpicture}
\caption{The affine $A_1$ quiver of a D2-brane on the $A_1$ surface, with the data used in the text. Node~$i$ is the fractional brane $S_i$ with FI parameter $\zeta_i$; for a mobile D2 the diagonal FI parameter vanishes, $\zeta_0+\zeta_1=0$, and $\zeta>0$ is the resolved chamber. The arrows $0\to1$ have charges $(D,s)=(0,1)$ and the arrows $1\to0$ have $(D,s)=(0,-1)$; their labels give the values on the stable branch \eqref{eq:A1branch}. The loops are the neutral adjoints $\phi_i$, the positions of the constituents along $\C_w$, and $W_{A_1}$ is \eqref{eq:WA1}.}
\label{fig:A1quiver}
\end{figure}
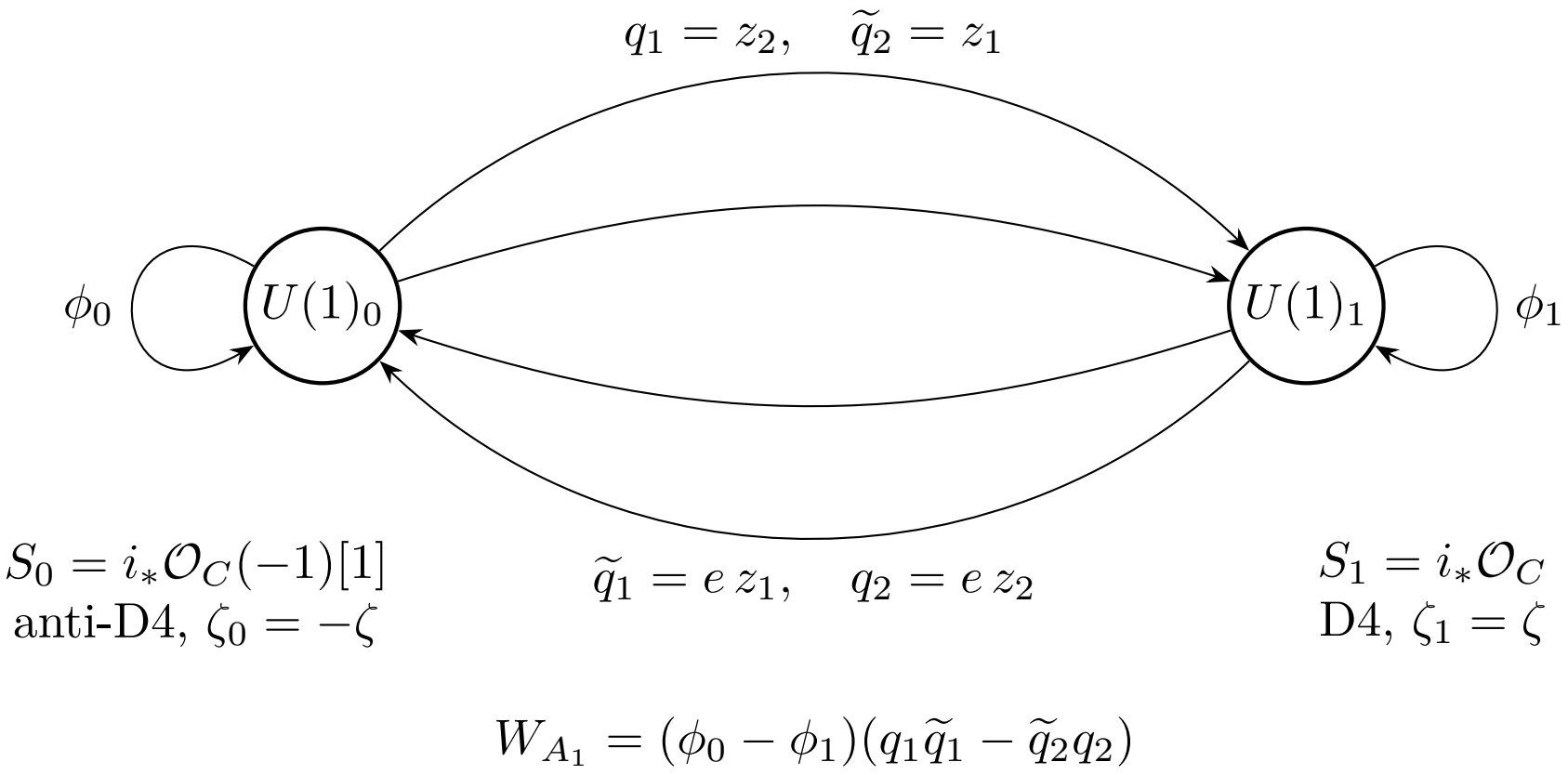

A D2 at $\C^2/\Z_2\times\C_w\times\R$ carries the affine $A_1$ quiver~\cite{DM} of \cref{fig:A1quiver}, with:
\begin{itemize}
\item gauge group $U(1)_0\times U(1)_1$;
\item bifundamentals $q_1,\tq_2:0\to1$ and $\tq_1,q_2:1\to0$, where an arrow $i\to j$ has charge $-1$ at $i$ and $+1$ at $j$;
\item adjoint chirals $\phi_0,\phi_1$, the positions of the two constituents along $\C_w$;
\item the superpotential
\begin{equation}\label{eq:WA1}
W_{A_1}=(\phi_0-\phi_1)(q_1\tq_1-\tq_2q_2).
\end{equation}
\end{itemize}
We write $D=c_0+c_1$ for the charge under the diagonal $U(1)$ (the whole D2) and $s=c_1$ for the relative charge.

For $\zeta>0$ the node-1 D-term forces $(q_1,\tq_2)\neq0$, while the F-term of $\phi_1$, $q_1\tq_1=\tq_2q_2$, is linear in $(\tq_1,q_2)$ with solutions proportional to $(\tq_2,q_1)$. This gives a unique $e$ on the stable locus:
\begin{equation}\label{eq:A1branch}
q_1=z_2,\qquad\tq_2=z_1,\qquad\tq_1=e\,z_1,\qquad q_2=e\,z_2 .
\end{equation}
The relative $U(1)$ acts on $(z_1,e,z_2)$ with charges $(1,-2,1)$, so that the quotient is $Y=\Tot\cO_{\PP^1}(-2)$, while the diagonal vector multiplet survives and describes the D2 at a point of $Y\times\C_w\times\R$. In the resolved geometry the two constituents are a D4 and an anti-D4 on the exceptional curve $C$ (\cref{sec:complex}): node~$i$ carries $S_i$, with $S_0$ the anti-D4 and $S_1$ the D4.

\subsection{Consistency conditions for the probe theory}
\label{sec:targets}
Let us now list what the mobile probe has to reproduce, namely the three checks provided by the reduced geometry:
\begin{enumerate}
\item the slope jump $(C\cdot N-F)$ and the average slope $k$;
\item a vanishing diagonal level (no Romans mass~\cite{GT}) on both sides of the D6;
\item the mobile branch $X_4$, with the M-theory coordinates realized as dressed monopoles and $U(1)_M=U(1)_{\mathrm{top}}$.
\end{enumerate}
Extra classical vacua are a separate question, which becomes relevant particularly when several D6-branes coincide.
\section{Fractional branes, flavor and recombination}
\label{sec:problem}

In this section we start from the natural quiver for a D6 on $C$, show that it fails, and trace the failure to a degree-zero class in the open-string complex. As we will see, recombination removes this class together with an extra flavor direction.

\subsection{The asymmetric quiver}
\label{sec:asym}
Near $C$ the D2 splits into the constituents of \cref{sec:orbifold}, and the natural way to add the D6 is a flavor node with one arrow into node~1 and two arrows out of node~0 (\cref{fig:quivers}a):
\begin{equation}\label{eq:Wasym}
W=W_{A_1}+P\,(\tq_1Q_1+q_2Q_2)\;=\;W_{A_1}+e\,P\,(z_1Q_1+z_2Q_2)\quad\text{on the branch}.
\end{equation}
\begin{figure}[htbp]
\centering
\begin{tikzpicture}[>=Stealth,font=\small,
  gauge/.style={circle,draw,thick,minimum size=9mm,inner sep=1pt},
  flav/.style={rectangle,draw,thick,minimum size=7mm,inner sep=2pt}]
\node[gauge] (n0) at (0,0) {$0$};
\node[gauge] (n1) at (3,0) {$1$};
\node[flav]  (F)  at (1.5,-2.4) {D6};
\draw[->] (n0) to[bend left=25] node[above] {$q_1,\tq_2$} (n1);
\draw[->] (n1) to[bend left=25] node[below] {$\tq_1,q_2$} (n0);
\draw[->] (n0) to[out=120,in=60,looseness=6] node[above] {$\phi_0$} (n0);
\draw[->] (n1) to[out=120,in=60,looseness=6] node[above] {$\phi_1$} (n1);
\draw[->] (n0) to[bend right=8]  (F);
\draw[->] (n0) to[bend right=28] node[left] {$Q_1,Q_2$} (F);
\draw[->] (F) -- node[right] {$P$} (n1);
\node at (1.5,-3.5) {(a) asymmetric quiver};
\node[gauge] (m0) at (7,0) {$U(1)_0$};
\node[gauge] (m1) at (10,0) {$U(2)$};
\node[flav]  (G)  at (10,-2.4) {D6};
\node[circle,fill,inner sep=1.2pt] (x) at (10,2) {};
\draw[->] (m0) to[bend left=25] node[above] {$A_1,A_2$} (m1);
\draw[->] (m1) to[bend left=25] node[below] {$T_1,T_2$} (m0);
\draw[->] (x) -- node[right] {$\Xi=(P,-\phi)$} (m1);
\draw[->] (G) -- node[right] {$\psi$} (m1);
\node at (8.5,-3.5) {(b) framed probe};
\end{tikzpicture}
\caption{Quivers for one D6 on $C$. (a) The asymmetric quiver with superpotential \eqref{eq:Wasym}, with one flavor arrow into node~1 and two out of node~0. (b) The framed probe of \cref{sec:framedconstr}, in which node~1 and the D6 line combine into $U(2)$ and the framing $\psi$ is charged under the D6 flavor symmetry. The doublet $\Xi$ is neutral under $U(1)_0$, the $T_i$ transform in $\det^{-1}$ of $U(2)$, and the decoupled center of mass $\Phi$ is omitted.}
\label{fig:quivers}
\end{figure}
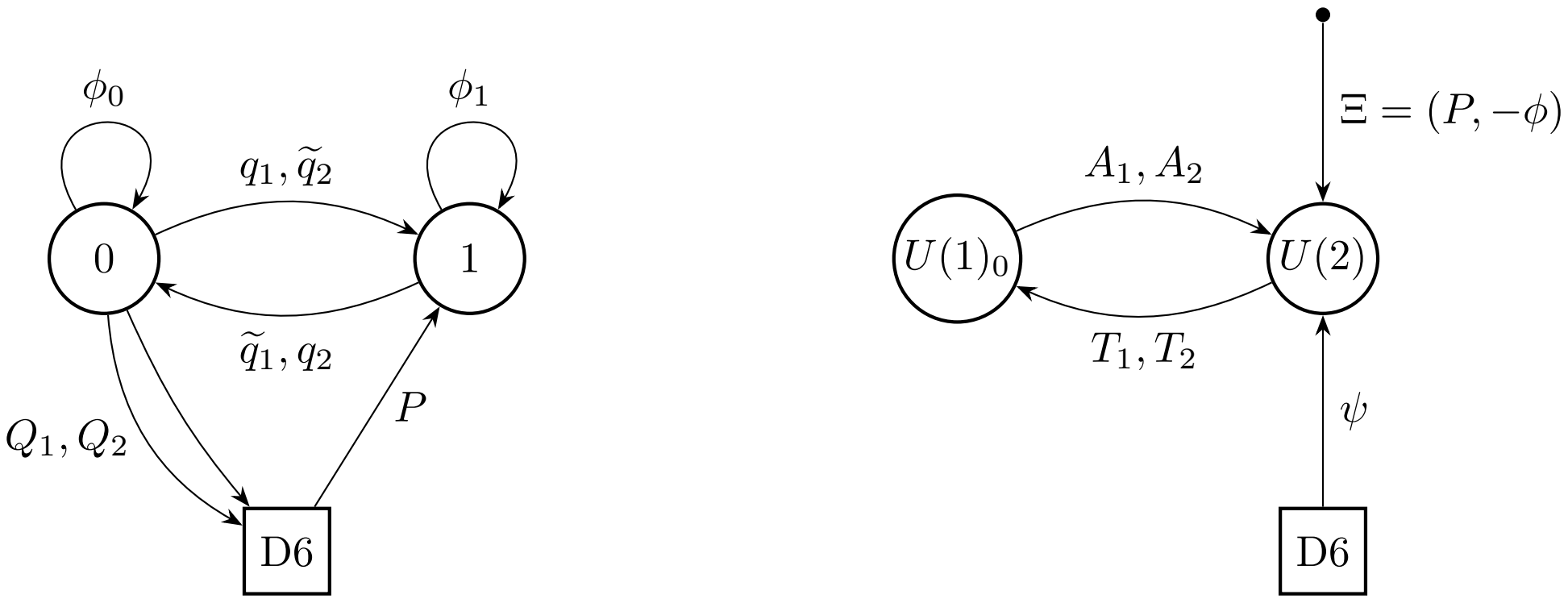
\begin{table}[htbp]
\centering\small
\begin{tabular}{lcccl}
\toprule
field & $(c_0,c_1)$ & $(D,s)$ & multiplet & meaning\\\midrule
$q_1,\tq_2$ & $(-1,1)$ & $(0,1)$ & chiral & homogeneous coordinates $z_2,z_1$ of $C$\\
$\tq_1,q_2$ & $(1,-1)$ & $(0,-1)$ & chiral & $e\,z_1,\ e\,z_2$\\
$\phi_0,\phi_1$ & $(0,0)$ & $(0,0)$ & chiral & positions of the constituents in $\C_w$\\
$P$ & $(0,1)$ & $(1,1)$ & chiral & D6--node-1 string\\
$Q_1,Q_2$ & $(-1,0)$ & $(-1,0)$ & chiral & node-0--D6 strings\\
\bottomrule
\end{tabular}
\caption{Fields of the asymmetric quiver with superpotential \eqref{eq:Wasym}, with node charges $(c_0,c_1)$ and diagonal and relative charges $(D,s)$.}
\label{tab:asym}
\end{table}
The fields and their charges are listed in \cref{tab:asym}, and for the conifold the bare levels are $(k_0,k_1)=(0,0)$. Two $Q$'s are necessary because a single coupling $Pq_2Q$ would vanish on $e\,z_2=0$, i.e.\ on $C$ and on the fiber $\{z_2=0\}$, whereas the doublet makes the mass $e(z_1Q_1+z_2Q_2)$ vanish only on $C$. However, since the $Q$'s enter only through this linear combination, the orthogonal combination never appears in $W$.

\subsection{Consistency checks of the asymmetric quiver}
\label{sec:fail}
To see what goes wrong, note that over $C$ the map $(z_1,z_2)$ sits in the globally nonsplit Euler sequence
\begin{equation}\label{eq:euler}
0\longrightarrow\cO_C(-1)\xrightarrow{(-z_2,z_1)^T}
\cO_C^{\oplus2}\xrightarrow{(z_1,z_2)}\cO_C(1)\longrightarrow0.
\end{equation}
In a local splitting, the kernel and quotient can be described by
\begin{equation}\label{eq:Qsplit}
\begin{aligned}
Q_{\mathrm{phys}}&=z_1Q_1+z_2Q_2, &\qquad (D,s)&=(-1,1),\\
Q_\perp&:\ Q=(-z_2,\,z_1)\,\chi, & (D,s)&=(-1,-1).
\end{aligned}
\end{equation}
The superpotential is $e\,PQ_{\mathrm{phys}}$, which is insensitive to shifts of $Q$ in the kernel and therefore leaves a massless direction throughout the stable locus. The line $Q_{\mathrm{phys}}$, on the other hand, is defined globally as the quotient. As a result, four checks fail.
\begin{enumerate}
\item \textbf{Parity anomaly.} Node~1 carries five fermions of odd charge (four bifundamentals and $P$), so \eqref{eq:parity} requires $k_1\in\Z+\tfrac12$, but the proposal has $k_1=0$. The mixed level fails as well, since $\sum sD=1$ is odd while $k_{sD}=0$.
\item \textbf{Wrong slope.} Across the D6 the relative--diagonal level jumps by $\Delta k_{sD}=\sum_Is_ID_I^2=1$, whereas the geometry requires $2$ (\cref{sec:conifoldred}).
\item \textbf{No M-theory lift.} The diagonal level jumps by $\Delta k_{DD}=\sum_ID_I^3=-1$, so it cannot vanish on both sides of the D6, and on at least one side the configuration carries Romans mass~\cite{GT}. Equivalently, the bare monopoles acquire $q_D(V_\pm)=+\tfrac12$.
\item \textbf{Extra branch.} At $e=0$, $\sigma=0$ there is a one-parameter family of vacua,
\begin{equation}\label{eq:extrabranch}
Q=(-z_2,z_1)\,\chi,\qquad \phi_0-\phi_1=P\chi,\qquad |P|=|Q|,\qquad |z|^2=\zeta-|P|^2 ,
\end{equation}
on which all F-terms vanish identically. Its invariant coordinate is $\phi_0-\phi_1$, which means that the constituents separate along $\C_w$. For $\zeta>0$, however, the fourfold is smooth and a single M2 has no such branch.
\end{enumerate}

\subsection{The complete open-string complex}
\label{sec:complex}
In order to understand these failures we now compute the full open-string complex of the fractional branes and the D6.

\paragraph{Objects.} We work in the derived category of $Y\times\C_w$~\cite{Douglas,Aspinwall}, where the fractional branes are
\begin{equation}
S_0=i_*\cO_C(-1)[1],\qquad S_1=i_*\cO_C,\qquad i:C\hookrightarrow Y .
\end{equation}
Since $\operatorname{ch}(i_*\cO_C(m))=[C]+(m+1)[\mathrm{pt}]$, $S_0$ is an anti-D4 on $C$ with no D2 charge and $S_1$ is a D4 with one unit. Together they make the regular D2:
\begin{equation}\label{eq:triangle}
S_1\to\cO_p\to S_0\xrightarrow{\ q\ }S_1[1],\qquad q\in\Ext^1(S_0,S_1)\cong H^0(\cO_C(1)).
\end{equation}
On $Y\times\C_w$ we take $\hS_i=S_i\boxtimes\cO_{w=0}$ and the D6 $\Ds=i_*\cO_C\boxtimes\cO_{\C_w}[1]$. Thus $\hS_i$ is the brane of node~$i$: $P\in\Ext^1(\Ds,\hS_1)$ is charged under $U(1)_1$, and $Q_{1,2}\in\Ext^1(\hS_0,\Ds)$ under $U(1)_0$. The shift $[1]$ of $\Ds$ is fixed at the end of \cref{app:twist}.

\paragraph{The complex.} With $\Ext^\bullet_Y(i_*L,i_*M)=H^\bullet(L^\vee M)\oplus H^{\bullet-1}(L^\vee M\otimes\cO(-2))$, $\Ext^\bullet(\cO_0,\cO_{\C})=\C[-1]$ and $\Hom(\cO_\C,\cO_0)=\C$ on $\C_w$, K\"unneth gives the complex in \cref{tab:complex} (details in \cref{app:ext}).
\begin{table}[htbp]
\centering\small
\begin{tabular}{llll}
\toprule
sector & $\dim\Ext^{0,1,2,3}$ & BV role & quiver name, $(c_0,c_1)$\\\midrule
$\hS_i\to\hS_i$ & $(1,1,1,1)$ & gauge, $\phi_i$, antifield, antighost & \\
$\hS_0\to\hS_1$ & $(0,2,2,0)$ & fields $q_1,\tq_2$; antifields of $\tq_1,q_2$ & $(-1,1)$\\
$\hS_1\to\hS_0$ & $(0,2,2,0)$ & fields $\tq_1,q_2$; antifields & $(1,-1)$\\\midrule
$\hS_1\to \Ds$ & $(\mathbf{1},0,1,0)$ & \textbf{ghost} $\varepsilon$; antifield of $P$ & $\varepsilon:(0,-1)$\\
$\Ds\to\hS_1$ & $(0,1,0,1)$ & field $P$; antighost & $(0,1)$\\
$\hS_0\to \Ds$ & $(0,2,0,0)$ & fields $Q_1,Q_2$ & $(-1,0)$\\
$\Ds\to\hS_0$ & $(0,0,2,0)$ & antifields of $Q$ & \\
\bottomrule
\end{tabular}
\caption{The open-string complex of the fractional branes $\hS_1,\hS_0$ and the D6 $\Ds$ on $Y\times\C_w$. Each entry of the second column lists $(\dim\Ext^0,\dim\Ext^1,\dim\Ext^2,\dim\Ext^3)$, and the degree-zero class $\varepsilon$ is in bold.}
\label{tab:complex}
\end{table}
The degree-one classes reproduce the asymmetric arrows, but in addition there is one mixed class of degree zero, $\varepsilon\in\Hom(\hS_1,\Ds)$, with $(D,s)=(-1,-1)$. Between a dynamical node and a framed object, such a class is an off-diagonal gauge parameter.

\subsection{Recombination and the global flavor complex}
\label{sec:mechanism}
Let us now see how recombination of the constituents acts on this complex, first without and then with the D6.

\paragraph{Recombination without the D6.} The arrows $q\in\Ext^1(S_0,S_1)\cong H^0(\cO_C(1))$ are the tachyon of the D4--anti-D4 pair on $C$, a section of $\cO_C(1)$, and on the stable locus $q\neq0$ (\cref{sec:orbifold}). A nonzero section of $\cO_C(1)$ vanishes at exactly one point, and by Sen's descent relations~\cite{SenTachyon,SenSpinors} the condensed pair leaves a D2 there. With $(q_1,\tq_2)=(z_2,z_1)$ the zero is $p=[z_1:z_2]$, the position of the regular D2 on $C$; this is the triangle \eqref{eq:triangle}.

\paragraph{The three mixed sectors.} With the D6 present, the mixed sectors are those of \cref{tab:mixed}.
\begin{table}[htbp]
\centering\small
\begin{tabular}{llll}
\toprule
pair & ND dir. & Hom degrees & content\\\midrule
regular D2 $\widehat{\cO}_p$ and D6 & 4 & $1,2$ & one flavor pair: BPS\\
$\hS_0$ (anti-D4 on $C$) and D6 & 2 ($\C_w$) & $1,2$ & $Q_1,Q_2$ and antifields\\
$\hS_1$ (D4 on $C$) and D6 & 2 ($\C_w$) & $0,1,2,3$ & $\varepsilon$, $P$, antifield of $P$, antighost\\
\bottomrule
\end{tabular}
\caption{Open strings between the D6 and the regular D2 or its fractional constituents. ``ND dir.'' counts the relative Neumann--Dirichlet directions.}
\label{tab:mixed}
\end{table}
The first row is computed in \cref{app:ext}: the regular D2 meets the D6 in the standard way. Both constituents have only two ND directions with the D6, but they differ by orientation and flux, and only $\hS_1$ has classes outside degrees $1,2$.

\paragraph{$\hS_1$ and the D6 are not mutually BPS.} For a stability condition, a nonzero morphism between two stable objects of the same phase is an isomorphism, and $\Hom(A,B)=0$ whenever $\phi(A)>\phi(B)$~\cite{Bridgeland,Douglas,Aspinwall}. Since $\hS_1\not\cong \Ds$ and $\Hom(\hS_1,\Ds)=\C$, either one of them is unstable or $\phi(\hS_1)<\phi(\Ds)$ strictly. In both cases $\hS_1$ and the D6 do not preserve a common supersymmetry. The obstruction is confined to the D4 constituent and the D6, which share the curve $C$ and differ only by the D6's extension along $\C_w$. We compute the corresponding string spectrum in \cref{sec:parallel}.

\paragraph{Recombination in the presence of the D6.} Applying $\Hom(-,\Ds)$ to the triangle \eqref{eq:triangle}, we find that the connecting map composes with the bound-state class $q$:
\begin{equation}\label{eq:connecting}
\Hom^0(\hS_1,\Ds)\longrightarrow\Hom^1(\hS_0,\Ds),\qquad \varepsilon\longmapsto\varepsilon\circ q=\varepsilon\,(-q_1,\ \tq_2) .
\end{equation}
This is the action of $\varepsilon$ on the $Q$'s, which we write out in \eqref{eq:epsaction} below. It is injective because $(q_1,\tq_2)=(z_2,z_1)\neq0$, its image is $Q_\perp$, and its cokernel is spanned by $Q_{\mathrm{phys}}$. Since $\Hom^1(\hS_1,\Ds)=0$, the long exact sequence then gives
\[
\Hom^0(\widehat{\cO}_p,\Ds)=0,\qquad \Hom^1(\widehat{\cO}_p,\Ds)=\C\,Q_{\mathrm{phys}},\qquad \Hom^1(\Ds,\widehat{\cO}_p)=\C\,P,
\]
which is the regular D2--D6 spectrum. In a gauge theory in which $\varepsilon$ is a gauge direction, this map is the action of that direction on the matter at the vacuum value $q$, so that the corresponding vector eats $Q_\perp$ with a mass growing with $|z|$. The field $q$ therefore does two things at once.
\begin{itemize}
\item As the D4--anti-D4 tachyon, it binds $S_1$ and $S_0$ into a D2 at $p$.
\item As a Higgs field for $\varepsilon$, it removes the degree-zero class of the D4 constituent together with the extra chiral $Q_\perp$ of the anti-D4 constituent.
\end{itemize}
In other words, recombination is the Higgsing of $\varepsilon$ in any Lagrangian that gauges it, such as the framed theory of \cref{sec:framed}, although the corresponding vector is not a light open string (\cref{sec:framedstatus}). What is left of the mixed open strings is the single flavor pair of a regular D2.

It will be useful to state this globally. Write $\pi:Y\to C$. On the recombined branch, suppressing the opposite-charge dual sector, the family of flavor complexes has the presentation
\begin{equation}\label{eq:globalflavor}
 \pi^*\cO_C(-1)
 \xrightarrow{\,(-z_2,z_1)^T\,}
 \cO_Y^{\oplus2}
 \xrightarrow{\,e(z_1,z_2)\,}
 \pi^*\cO_C(-1)
\end{equation}
in degrees $0,1,2$. The first map is \eqref{eq:connecting}, while the second is the flavor mass differential from \eqref{eq:Wasym}, with $e$ the tautological section of $\pi^*\cO_C(-2)$; their composition vanishes. Since the Euler sequence identifies the cokernel of the first map with $\pi^*\cO_C(1)$, \eqref{eq:globalflavor} reduces to multiplication by $e$ from $\pi^*\cO_C(1)$ to $\pi^*\cO_C(-1)$ in degrees $1,2$. Its derived fiber has one class in each of these degrees at $e=0$ and is acyclic at $e\ne0$; these classes are the surviving flavor and its dual in the mixed deformation complex, with the opposite arrow supplied by the reverse open-string sector. The calculation extends fiberwise to a direct sum for coincident D6-branes.

\subsection{The degree-zero symmetry}
\label{sec:eps}
\paragraph{Action on the fields.} The class $\varepsilon$ acts through $m_2(\varepsilon,q)\in\Ext^1(\hS_0,\Ds)$, which shifts the $Q$'s, and through $m_2(P,\varepsilon)\in\Ext^1(\hS_1,\hS_1)$, which shifts $\phi_1$, while the other compositions land in $\Ext^1(\hS_1,\Ds)=0$ and $\Ext^1(\Ds,\Ds)=0$. In the basis fixed by $W$,
\begin{equation}\label{eq:epsaction}
\delta Q_1=-q_1\,\varepsilon,\qquad\delta Q_2=\tq_2\,\varepsilon,\qquad\delta\phi_1=-P\,\varepsilon ,
\end{equation}
and $\delta W=0$ off shell, since $\delta W_{\mathrm{fl}}=-P\varepsilon(q_1\tq_1-\tq_2q_2)$ is canceled by $\delta W_{A_1}$. This is the Maurer--Cartan gauge invariance of the cyclic $A_\infty$ potential restricted to a degree-zero class. The holomorphic symmetry group of $W$ therefore contains $(\C^*)^2\ltimes\C_\varepsilon$.

\paragraph{The spectrum after the quotient.} 
\begin{itemize}
\item On $z\neq0$, $\C_\varepsilon$ acts freely on the doublet along the Euler-sequence kernel, and the quotient leaves $(P,Q_{\mathrm{phys}})$ with $W=e\,PQ_{\mathrm{phys}}$.
\item The extra branch \eqref{eq:extrabranch} lies in the $\C_\varepsilon$-orbit of $(P,Q=0,\phi_0-\phi_1=0)$. As we will see, a point in that orbit with $P\neq0$ is excluded by the framed moment maps in \cref{sec:framedconstr}.
\item On the mobile slice the relevant signed one-loop sums can be computed with the formal spectrum $[P]+[Q_1]+[Q_2]-[\varepsilon]$, and the Euler sequence \eqref{eq:euler} gives the corresponding bundle identity with the physical flavor line. \Cref{sec:framedoneloop} shows how the framed fields realize these sums.
\end{itemize}
\begin{table}[htbp]
\centering\small
\begin{tabular}{lcccccc}
\toprule
spectrum & slope jump & $\Delta k_{DD}$ & $\sum s^2$ at node 1 & $\sum sD$ & $q_s(V_\pm)$ & $q_D(V_\pm)$\\\midrule
$P,Q_1,Q_2$ & 1 & $-1$ & 5 (odd) & 1 (odd) & $-\tfrac12$ & $+\tfrac12$\\
$P,Q_1,Q_2$ minus $\varepsilon$ & 2 & 0 & 4 (even) & 0 (even) & $-1$ & 0\\
geometry & $-C\cdot C=2$ & 0 & -- & -- & $-1$ & 0\\
\bottomrule
\end{tabular}
\caption{One-loop data of the asymmetric spectrum, of the formal spectrum with the ghost $\varepsilon$ removed, and of the geometry.}
\label{tab:oneloop}
\end{table}
An Euler-pairing ``index'' $n_i=-\PP^1_i\cdot\Sigma$~\cite{CheungYin} counts $\varepsilon$ with the same sign as $P$, and so gives the correct charges. Note, however, that it is correct for the quotient theory, not for the Lagrangian \eqref{eq:Wasym}.

\subsection{No-go statements}
\label{sec:nogo}
Before constructing a Lagrangian that realizes this quotient, let us note three obstructions. 
\begin{enumerate}
\item \textbf{No unitary gauging on these fields.} A vector multiplet gauges a compact group, which preserves a Hermitian metric on the chirals, so that its complexification is reductive and acts semisimply. The shift \eqref{eq:epsaction}, on the other hand, acts on $(q,\tq,P,Q,\phi)$ by a nonzero nilpotent transformation, so $(\C^*)^2\ltimes\C_\varepsilon$ cannot be gauged on these fields alone. A larger reductive group acting on more fields can still contain it, as the stabilizer of the additional field (\cref{sec:framedconstr}).
\item \textbf{No superpotential mass for $Q_\perp$.} Such a mass would need a holomorphic splitting $\cO^2\to\cO(-1)$ of the Euler sequence \eqref{eq:euler} along $C$, but $\Hom(\cO,\cO(-1))=0$.
\item \textbf{No single flavor pair.} Single-node arrows have $(D,s)\in\{(1,1),(1,0)\}$ for $P$ and $\{(-1,-1),(-1,0)\}$ for $Q$, so $s_P+s_Q\in\{-1,0,1\}$, whereas a D6 on $C$ needs $s_P+s_Q=-C\cdot C=2$. The root cause is that $C$ is not the zero set of a function: $\cO_Y(C)|_C=\cO(-2)$, and quiver paths produce the normal coordinate $e$ only multiplied by $z$'s.
\end{enumerate}
By contrast, a D6 on the reducible curve $C+\gamma_p$, with $\gamma_p$ the fiber over $p=[\beta:-\alpha]$, couples as $W\supset P(\alpha\tq_1+\beta q_2)Q$, which is the single-bifundamental rule of~\cite{BCC1}, and all checks pass. The obstruction is therefore specific to compact D6 components, i.e.\ to every compact $\PP^1_i$ of an ADE surface.

Realizing the quotient by $\varepsilon$ in a Lagrangian thus requires an extra gauge symmetry, since a multiplier only selects a subspace, and every kernel built from the four arrows selects $Q_\perp$ rather than $Q_{\mathrm{phys}}$. One option promotes the kernel of $(-q_1,\tq_2)$ to an auxiliary $U(1)$ node, Higgsed by a bifundamental, which reproduces the mobile-branch data and the $A_n$ slope jumps. For $N$ D6-branes on $\PP^1_i\subset A_n$ the auxiliary node has embeddings $\iota_\pm$ into the neighboring nodes $i\pm1$, and the node FI parameters jump by $2N$ at node~$i$ and by $-N$ at nodes $i\pm1$, which is $(C\cdot N)_j$. However, a scan of its parity-consistent single-node completions in three orientations, with vanishing residual levels and Higgsed-direction level entries up to $\pm4$ in one orientation and $\pm3$ in the other two ($1016$ cases in all), finds a topological vacuum or spurious branch components in every case, located where the auxiliary node is un-Higgsed. We therefore use a framing instead (\cref{sec:framed}).

\section{The framed quiver for a single D6-brane}
\label{sec:framed}

In this section we construct a unitary gauge theory that realizes the degree-zero symmetry of \cref{sec:problem}, and show that it reproduces the conifold.

\subsection{Construction}
\label{sec:framedconstr}
\paragraph{The degree-zero algebra.} The construction is suggested by the structure of the degree-zero algebra of \cref{sec:complex}. At $w=0$ the D6 and $\hS_1$ are two branes on the same curve with the same line bundle $\cO_C$, and two coincident such branes would have degree-zero algebra $\mathfrak{gl}(2)$. The extension of the D6 along $\C_w$ changes this in two ways.
\begin{itemize}
\item The Koszul complex of a point in $\C_w$, with the shift $[1]$ of $\Ds$, puts $\Hom(\hS_1,\Ds)$ in degree $0$ but moves $\Hom(\Ds,\hS_1)$ to degree $1$, where it is the field $P$.
\item The self-morphisms of $\Ds$ have non-compact support and give a flavor symmetry, not a gauge symmetry.
\end{itemize}
What remains in degree zero is the $U(1)$ of $\hS_1$ (node~1) together with $\varepsilon$:
\begin{equation}\label{eq:stab}
\left\{\begin{pmatrix}g&0\\ \varepsilon&1\end{pmatrix}\right\}=\Stab(\psi_0)\subset GL(2),\qquad\psi_0=(0,1)^T .
\end{equation}
This group is not reductive, which is why the first no-go of \cref{sec:nogo} applies. It does, however, sit in the reductive group $GL(2)$ with quasi-affine quotient $GL(2)/\Stab(\psi_0)=\C^2\setminus\{0\}$, which is what the construction below uses.

\paragraph{Idea.} A gauge theory whose complexified gauge group is a subgroup $H\subset G$, with $G$ reductive, can be written as a $G$ gauge theory with one more field valued in $G/H$, as long as the D-terms keep that field on the free orbit. This is made precise by two standard facts:
\begin{itemize}
\item $G\times_HX\simeq(G/H)\times X$ when the $H$-action on $X$ extends to $G$, and $\C[G\times_HX]^G\simeq\C[X]^H$; this transfer principle underlies the reductive envelopes of non-reductive geometric invariant theory~\cite{DoranKirwan};
\item by Kempf--Ness, the K\"ahler quotient by the compact form of $G$ equals the holomorphic quotient of the semistable locus~\cite{KN,King}.
\end{itemize}
For $H=\Stab(\psi_0)$ in \eqref{eq:stab} and $G=GL(2)$ we have $G/H=\C^2\setminus\{0\}$. We therefore enlarge node~1: we let $\cW=\mathcal V_1\oplus L_F$ be two-dimensional, where $L_F$ is a dynamical copy of the D6 Chan--Paton line, gauge $U(\cW)=U(2)$, and add one chiral field $\psi\in\cW$, the \emph{framing}, whose expectation value identifies $L_F$ with the D6. If every semistable point has $\psi\neq0$, we may then set $\psi=\psi_0$, and the residual group is $\Stab(\psi_0)$, unipotent part included.

\paragraph{Field content.} We write charges as $(c_0;\,w_1,w_F)$, with $w_1,w_F$ the Cartan generators of $U(2)$ on the two slots of $\cW$, and write doublets as (first slot, second slot). The fields are listed in \cref{tab:framed}, and the quiver is shown in \cref{fig:quivers}b.
\begin{table}[htbp]
\centering\small
\begin{tabularx}{\textwidth}{@{}llllX@{}}
\toprule
field & $U(1)_0$ & $U(2)$ & components and charges & meaning\\\midrule
$A_1=(q_1,\,-Q_1)$ & $-1$ & $\mathbf 2$ & $q_1{:}(-1;1,0)$, $Q_1{:}(-1;0,1)$ & coordinate $z_2$; node-0--D6 string\\
$A_2=(\tq_2,\,Q_2)$ & $-1$ & $\mathbf 2$ & $\tq_2{:}(-1;1,0)$, $Q_2{:}(-1;0,1)$ & coordinate $z_1$; node-0--D6 string\\
$\Xi=(P,\,-\phi)$ & $0$ & $\mathbf 2$ & $P{:}(0;1,0)$, $\phi{:}(0;0,1)$; D6 flavor $-1$ & D6--node-1 string; relative position $\phi=\phi_0-\phi_1$\\
$T_1=\tq_1,\ T_2=q_2$ & $+1$ & $\det^{-1}$ & $(1;-1,-1)$; D6 flavor $+1$ & $e\,z_1,\ e\,z_2$\\
$\psi$ & $0$ & $\mathbf 2$ & $(0;1,0)$, $(0;0,1)$; D6 flavor $-1$ & framing; $\langle\psi\rangle=(0,v)$\\
$\Phi$ & $0$ & $\mathbf 1$ & -- & center of mass in $\C_w$, decoupled\\
$V_0$, $V_\cW$ & & & & vector multiplets of $U(1)_0$ and $U(2)$\\
\bottomrule
\end{tabularx}
\caption{Field content of the framed $U(1)_0\times U(2)$ probe for one D6. Charges are written as $(c_0;w_1,w_F)$. The D6 flavor charges follow the conventions of \cref{sec:framedN}, with $\Xi\in\cW\otimes\det_F^{-1}$ and $T_i\in\Hom(\Lambda^2\cW,\mathcal V_0)\otimes\det_F$. Since $\psi$ does not appear in \eqref{eq:Wframed}, rotating $\psi$ alone is a further symmetry for one D6; for $A_n$ the coupling $\Delta\psi$ in \eqref{eq:WframedAn} requires the assignment shown.}
\label{tab:framed}
\end{table}
The superpotential is
\begin{equation}\label{eq:Wframed}
W=\det(\Xi,A_1)\,T_1-\det(\Xi,A_2)\,T_2=\phi\,(q_1\tq_1-\tq_2q_2)-P\,(\tq_1Q_1+q_2Q_2).
\end{equation}
It equals the asymmetric superpotential \eqref{eq:Wasym} after $P\to-P$, so that the framed theory differs from the asymmetric quiver in two ways: node~1 and the D6 line become the two slots of one $U(2)$, and $\psi$ is added. For the conifold all Chern--Simons levels vanish, and the FI parameters are $\zeta_0$ for $U(1)_0$ and one $\zeta_\cW$ for $U(2)$. A mobile D2 requires $\zeta_0+\zeta_\cW=0$, while the geometric chamber is $\zeta_\cW>0$.

\paragraph{Framed realization.} Let us now show that this theory has the required vacua. For $\zeta_\cW>0$ and $\zeta_0=-\zeta_\cW$, we find the following.
\begin{enumerate}
\item In the gauge $\psi=(0,v)$ with $v\neq0$, the residual complexified gauge group is $\C^*_0\times\Stab(\psi_0)$. Its unipotent part acts as $\delta Q_1=-q_1\varepsilon$, $\delta Q_2=\tq_2\varepsilon$, $\delta\phi=-P\varepsilon$, $\delta P=0$, which after the sign change $P_{\mathrm{asym}}=-P$ in \eqref{eq:Wframed} is \eqref{eq:epsaction}.
\item Every classical vacuum at $\sigma=0$ has $\Xi=0$ and $\psi\neq0$, and both $A_i$ are orthogonal to $\psi$ in the moment-map representative.
\item The interacting Higgs quotient at $\sigma=0$ is $Y=\Tot\cO_{\PP^1}(-2)$, and the center-of-mass field $\Phi$ supplies a free factor $\C_w$.
\end{enumerate}
The stabilizer action follows from multiplication by $E_{21}$. Suppose now that the field $\Xi$ is nonzero. The F-terms then imply $T_i=0$ and $A_i\parallel \Xi$, and the $U(1)_0$ equation fixes $\sum_i\|A_i\|^2=\zeta_\cW$. In the unit direction parallel to $\Xi$, the $U(2)$ moment map is therefore at least $\zeta_\cW+\|\Xi\|^2$, which contradicts the required value $\zeta_\cW$. Thus $\Xi=0$, and
\[
\sum_i A_i A_i^\dagger+\psi\psi^\dagger
=(\zeta_\cW+|T_1|^2+|T_2|^2)\mathbf 1_2 .
\]
If $\psi=0$, taking the trace contradicts $\sum_i\|A_i\|^2=\zeta_\cW+|T_1|^2+|T_2|^2$. In the direction orthogonal to $\psi$, on the other hand, the $A_i$ supply the full eigenvalue $\zeta_\cW+|T_1|^2+|T_2|^2$. Since this exhausts their total squared norm, both $A_i$ are orthogonal to $\psi$ in the moment-map representative.

In the holomorphic quotient we put $\psi=(0,v)$ and use the unipotent action to remove the components of $A_i$ parallel to $\psi$ on the moment-map locus. The remaining F-term is $q_1T_1-\tq_2T_2=0$, with $(q_1,\tq_2)\ne0$, and the relative $\C^*$ acts as in \eqref{eq:A1branch}, which gives the stated quotient.

\subsection{Where the extra fields go, and the effective levels}
\label{sec:framedoneloop}
Let us now see what happens to the additional fields on the geometric branch. There $\psi=(0,v)$ and $q\neq0$ break $U(2)$ to the $U(1)$ of the first slot, so that both off-diagonal complex directions of $\mathfrak{gl}(2)$ are broken, and each eats one chiral:
\begin{itemize}
\item $E_{12}$ moves the D6 slot into the node-1 slot; it acts on $\psi$ and eats $\psi_{\mathrm{top}}$.
\item $E_{21}=\varepsilon$ annihilates $\psi$ but acts on the doublets, $\delta(Q_1,Q_2)=\varepsilon(-q_1,\tq_2)$, and eats $Q_\perp$. This is the Higgsing of \cref{sec:mechanism}.
\end{itemize}
At $e=0$, $r=0$ the light flavor spectrum is therefore $(P,Q_{\mathrm{phys}})$ with $W=e\,PQ_{\mathrm{phys}}$. The shift of $Q_\perp$ is the $E_{21}$ gauge direction, while the remaining flavor vev is excluded from the single-D6 vacuum by the moment-map argument in \cref{sec:framedconstr}.

\paragraph{Effective levels and slopes.} The framing fixes $w_F$, so the diagonal direction is $m_D=(1;1,0)$, and $\sigma=r\,m_D$ with $r$ the position. The charged fields are $P$ ($(D,s)=(1,1)$, mass $r$), $Q_{1,2}$ ($(-1,0)$, mass $-r$), $\psi_{\mathrm{top}}$ ($(1,1)$, mass $r$) and the off-diagonal vectors $W^\pm$ ($\pm(1,1)$, mass $\pm r$), of which the $W^\pm$ cancel in every one-loop shift. Because these shifts change sign when all charges and real masses are reversed together, we have $[\psi_{\mathrm{top}}]\equiv-[\varepsilon]$: a field of charge $(1,1)$ contributes like the ghost of charge $(-1,-1)$ counted with a minus sign. In this sense the framed theory realizes the virtual representation of \cref{sec:eps} with ordinary fields.

With $W^\pm$ included, the spectrum $P,Q_1,Q_2,\psi_{\mathrm{top}}$ has slope jump $2$ and $\Delta k_{DD}=0$, which are the geometric values in \cref{tab:oneloop}. Its six odd fields at node~1 and $\sum sD=2$ have the same parity as the entries $4$ and $0$ of the formal spectrum there; the values themselves differ because $[\psi_{\mathrm{top}}]\equiv-[\varepsilon]$ holds only for the odd one-loop shifts.

Since each Cartan generator acts with odd charge on six fields, the $SU(2)$ sees four doublets, and all mixed sums $\sum Q_aQ_b$ are even, every level may be an integer. Solving the full $U(2)$ D- and F-terms numerically at fixed $r$ confirms the area $\zeta_\cW+|r|$ of $C$, which we derive analytically in \cref{sec:levels} below. The diagonal monopoles have $q(V_\pm)=(1;-1,-1)$, the charge of $T$; after freezing $w_F$ this becomes $q_s=-1$, $q_D=0$.

\paragraph{Diagnosis of the asymmetric quiver.} We can now see precisely what goes wrong with the asymmetric Lagrangian \eqref{eq:Wasym}: it is the framed theory with $\psi_{\mathrm{top}}$ and the off-diagonal vector multiplet deleted. The parity anomaly, the slope jump and the jump of the diagonal level, which would induce Romans mass, all fail because $\psi_{\mathrm{top}}$ is missing, while the extra branch appears because the gauge direction $E_{21}$ is missing.

\paragraph{Coordinates on the mobile branch.} The determinants $z_1:=\det(\psi,A_2)$ and $z_2:=\det(\psi,A_1)$ are semi-invariants, which in the framing gauge reduce to $-v\,\tq_2$ and $-v\,q_1$. The $T_iz_j$ give the functions $e\,z_iz_j$ on the surface up to normalization, and the gauge-invariant monopole dressings are $V_+z_i$ and $V_-z_i$. Their ring relation follows from the abelian mobile-branch calculation in \cref{sec:levels,sec:SUNk}.

\subsection{What the framed theory is}
\label{sec:framedstatus}
\paragraph{No extra light open strings.} We do not have a physical derivation of the additional fields. By \eqref{eq:S0D6spectrum}, the $\hS_1$--D6 sector contains no light vector multiplet and nothing with the quantum numbers of $\psi$ at a mass of order $g\sqrt{t_C}$, so the off-diagonal $U(2)$ vector multiplet, the slot $L_F$ and $\psi$ are not light open strings. The framed theory therefore has the status of a gauged linear sigma model: a Lagrangian chosen to reproduce the low-energy data. In fact, the fractional $U(1)$'s have the same status away from the orbifold point, since they too are Higgsed with masses of order $g\sqrt{t_C}$. Our $H=\C_\varepsilon\rtimes\C^*$ is a graded unipotent group (the node-1 $\C^*$ acts on $\varepsilon$ with one nonzero weight), for which the quotient is well behaved when semistability and stability coincide~\cite{BDHK}, which is the situation of \cref{sec:framedconstr}.

\paragraph{Holomorphic quotient and one-loop matching.} The open locus $\psi\neq0$ realizes the holomorphic stabilizer quotient of the fractional F-flat fields, with stability induced by the framed FI parameters. On the frozen-framing slice $\sigma=(\sigma_0;\sigma_1,0)$ at zero background flavor mass, the dynamical-gauge one-loop contributions to the effective Chern--Simons levels, effective FI parameters and bare monopole charges agree with those obtained from the formal spectrum $[P]+[Q_1]+[Q_2]-[\varepsilon]+[q,\tq,T]$. To see this, note that the determinant superpotential restricts to \eqref{eq:Wasym} in the framing gauge, and the residual complex group is the stabilizer in \cref{sec:framedconstr}, so taking the stable quotient gives the holomorphic comparison. On the stated slice, the ordinary chiral $\psi_{\mathrm{top}}$ has the opposite charges and real mass to the formal contribution of $\varepsilon$. Each of the three sums in \eqref{eq:zetaeff} and \eqref{eq:moncharge}, including the level shift obtained from \eqref{eq:zetaeff}, changes sign when a charge and its real mass are reversed together. The vector roots contribute in canceling pairs, and the remaining charged fields have the charges of the asymmetric spectrum.
The monopole multiplication law is not covered by this statement; we determine it separately in \cref{sec:levels}, from the abelian GLSM of \cref{sec:benchmark}.

\paragraph{Range of validity.} The D-term argument of \cref{sec:framedconstr} forces $\psi\neq0$ at $\sigma=0$ in the chamber $\zeta_\cW>0$ for a single D6. The same sign decides whether the IIA reduction has a D6 on $C$ (\cref{sec:conifoldred}): for $\zeta<0$ the circle has two isolated fixed points, and at $\zeta=0$ only the tip. In the framed theory at $\zeta_\cW<0$, on the other hand, $\psi$ may vanish, and a semiclassical scan of the one-loop vacuum equations finds candidates off the geometric branch, namely topological points and a branch with only $T\neq0$. The framed description, like any description with a D6 on $C$, therefore applies for $\zeta>0$. This is the expected behavior of a fractional-brane description, which is tied to a chamber of the stability space, whereas frame (b) (\cref{sec:conifoldred,sec:twocircles}) covers both signs.

\subsection{The abelian GLSM on the geometric branch}
\label{sec:benchmark}
In the framing gauge, the vacuum analysis of \cref{sec:framedconstr} reduces the framed theory on the geometric branch to an abelian $\cN=2$ GLSM. As it will be useful later, we note that this GLSM can also be written down directly for a D2 at a generic point of $Y$ with $N$ D6-branes on $C$ (\cref{tab:benchmark}).
\begin{table}[htbp]
\centering\small
\begin{tabularx}{\textwidth}{@{}lcccX@{}}
\toprule
field & $U(1)_D$ & $U(1)_s$ & multiplet & meaning\\\midrule
$z_1,z_2$ & 0 & $+1$ & chiral & homogeneous coordinates of $C$\\
$e$ & 0 & $-2$ & chiral & normal coordinate to $C$ in $Y$\\
$\Phi$ & 0 & 0 & chiral & position $w$\\
$P_f$ & $+1$ & $a$ & chiral & D6--D2 strings, $f=1,\dots,N$\\
$Q_f$ & $-1$ & $2-a$ & chiral & D2--D6 strings\\
$V_D$, $V_s$ & & & vector & D2 photon ($\sigma_D=r$); GLSM vector of $Y$ (Higgsed)\\
\bottomrule
\end{tabularx}
\caption{The abelian GLSM for a mobile D2 with $N$ D6-branes on $C$. The twist $a$ is fixed to $a=1$ by the framed theory.}
\label{tab:benchmark}
\end{table}
This GLSM has $W=e\sum_fP_fQ_f$, real masses $\pm(\sigma_D-m)$ for the D6 position $m$, and levels $k_{DD}=0$, $k_{sD}=k$, $k_{ss}=0$. The framed theory gives the twist $a=1$, since $Q_{\mathrm{phys}}=z_1Q_1+z_2Q_2$ has $(D,s)=(-1,1)$, and we then find:
\begin{itemize}
\item $\zeta^{\mathrm{eff}}_s(\sigma_D)=\zeta_s+k\sigma_D+N|\sigma_D-m|$, so the slope jumps by $2N$ and the average slope is $k$;
\item the effective diagonal level vanishes on both sides;
\item $q_s(V_\pm)=\mp k-N$, $q_D(V_\pm)=0$, and $V_+V_-=e^N$ by \eqref{eq:SQEDrel};
\item at $e=0$, $\sigma_D=m$, $N=1$ there is no Higgs branch, since $PQ=0$ and $|P|=|Q|$ give $P=Q=0$.
\end{itemize}
The twist $a$ only affects the level of the Higgsed $U(1)_s$, through $|\Delta k_{ss}|=4N|a-1|$. The relative level $k_{ss}=0$, in turn, is fixed by three independent arguments:
\begin{itemize}
\item the vacuum structure: for the conifold, $k_{ss}\neq0$ gives an isolated vacuum at $\sigma_s=-\zeta_s/k_{ss}$ (\cref{sec:vacua});
\item frame (b): each of its two flavor pairs contributes oppositely to $\zeta^{\mathrm{eff}}$, so it has no isolated vacuum, and frame (a) must agree;
\item the Aganagic--Vafa derivation of the flux coupling as a BF term $N\int A_0\wedge F_1$ between the center-of-mass and relative $U(1)$'s~\cite[\S6.1]{AV}, which is $k_{sD}\neq0$ with $k_{ss}=0$.
\end{itemize}
Taking the Wess--Zumino levels $\pm n$ of the D4 and the anti-D4 (\cref{sec:lens}) as bare levels of the abelian GLSM would give $k_{ss}=n$, which is excluded by all three. These levels are instead effective levels on the fractional Coulomb branch of the framed theory, which reproduces them (\cref{sec:pernodeframed}). We stress, however, that the framed theory and the abelian GLSM are \emph{not} identical above the Higgsing scale $|v|^2\sim\zeta_\cW$, where $\psi_{\mathrm{top}}$ and the massive vectors change the one-loop shifts, so that their vacuum structures must be compared separately.

\subsection{Reconstructing the conifold}
\label{sec:uplift}
We are now ready to recover the conifold from the framed theory.

\paragraph{Slope and monopoles.}
\label{sec:levels}
Along $\sigma=r(1;1,0)$ the two massive chirals of node-1 charge $+1$, $P$ and $\psi_{\mathrm{top}}$, each contribute $\frac12|r|$ to the relative FI parameter, while the massive fields give no net diagonal level shift (\cref{sec:framedoneloop}). With vanishing levels this gives
\[
 t_C(r)=\zeta_\cW+|r|,
\]
which is the slope jump two of \eqref{eq:tconifold}. Comparing the two, we see that $\zeta_\cW$ is the resolution parameter $\zeta$, which is also the relative FI parameter $\zeta_s$ of the abelian GLSM in \cref{sec:benchmark}. The diagonal monopoles have $q_s(V_\pm)=-1$ and $q_D(V_\pm)=0$ (\cref{sec:framedoneloop}). Finally, the local mobile flavor sector is the abelian GLSM of \cref{sec:benchmark} with $N=1$, i.e.\ abelian SQED with one pair of complex mass $e$, so that $V_+V_-=e$ by \eqref{eq:SQEDrel}.

\paragraph{The mobile conifold geometry.}
\label{sec:mobileconifold}
For $N=1$, $k=0$, the dressed coordinates $y_a=V_+z_a$ and $\widetilde y_a=V_-z_a$ obey $y_1\widetilde y_2=y_2\widetilde y_1$, and the corresponding affine coordinate ring, including the free field $\Phi$, is
\[
\C[y_1,y_2,\widetilde y_1,\widetilde y_2,\Phi]/(y_1\widetilde y_2-y_2\widetilde y_1).
\]
In the positive FI chamber we can eliminate $e$ using $V_+V_-=e$. The residual quotient then has weights $(1,1,-1,-1)$ on $(z_1,z_2,V_+,V_-)$, with $(z_1,z_2)\ne0$, which is the small resolution $\Tot\big(\cO_{\PP^1}(-1)^{\oplus2}\big)\times\C_w$, with $U(1)_M=U(1)_{\mathrm{top}}$.

\subsection{Compact cycles in \texorpdfstring{$A_n$}{An} surfaces}
\label{sec:framedAn}
The construction extends to one D6 on any compact curve $C_i$ of an $A_n$ surface, whose two neighbors in the affine quiver are now different. We shall see that reproducing the exchanged geometry of \cref{sec:ademirror} requires in addition a monopole superpotential, which we propose for $A_2$ and for the end curves $C_1$ and $C_n$ of the chain.

The affine $A_n$ quiver has nodes $j\in\Z_{n+1}$, arrows $a_j:j\to j+1$ and $b_j:j+1\to j$, adjoint chirals $\phi_j$ and
\begin{equation}\label{eq:WAn}
W_{A_n}=\sum_{j}(\phi_j-\phi_{j+1})\,a_jb_j ,
\end{equation}
which for $n=1$ is \eqref{eq:WA1} with $(a_0,b_0,a_1,b_1)=(q_1,\tq_1,q_2,\tq_2)$. Node~$i$ has the incoming arrows $a_{i-1}$, $b_i$ and the outgoing arrows $b_{i-1}$, $a_i$.

\paragraph{Open strings.} For a D6 on $C_i$, the formulas of \cref{app:ext} in the McKay basis $S_0=\cO_Z$, $Z=\sum_jC_j$, $S_j=\cO_{C_j}(-1)[1]$, with $\Ds=i_*\cO_{C_i}(-1)\boxtimes\cO_{\C_w}[1]$, give one degree-one class between $\hS_i$ and the D6, one between the D6 and each neighbor $\hS_{i\pm1}$, and a degree-zero class between the D6 and $\hS_i$; $\cO_Z$ contributes only for an end curve, where $Z\cdot C_i=-1$, and the other branes not at all. After the duality $\mathrm{RHom}(-,\cO_Y)[2]$, which reverses all arrows and for $n=1$ gives the basis of \cref{sec:complex}, the flavor arrows are $P:\mathrm{D6}\to i$ and $Q_\mp:i\mp1\to\mathrm{D6}$, with $\varepsilon\in\Hom(\hS_i,\Ds)$ and
\begin{equation}\label{eq:WasymAn}
W=W_{A_n}+P\,(b_{i-1}Q_-+a_iQ_+).
\end{equation}
The degree-zero symmetry
\begin{equation}\label{eq:epsactionAn}
\delta Q_-=-a_{i-1}\,\varepsilon,\qquad \delta Q_+=b_i\,\varepsilon,\qquad \delta\phi_i=-P\,\varepsilon
\end{equation}
leaves \eqref{eq:WasymAn} invariant off shell, and for $n=1$ these reduce to \eqref{eq:Wasym} and \eqref{eq:epsaction}.

\begin{figure}[htbp]
\centering
\begin{tikzpicture}[>=Stealth,font=\small,
  gauge/.style={circle,draw,thick,minimum size=9mm,inner sep=1pt},
  flav/.style={rectangle,draw,thick,minimum size=7mm,inner sep=2pt}]
\node[gauge,minimum size=11mm] (n)  at (0,0)      {$U(2)$};
\node[gauge] (nm)  at (-3.4,1.3)  {$i{-}1$};
\node[gauge] (np)  at (3.4,1.3)   {$i{+}1$};
\node[gauge] (nmm) at (-5.0,3.6)  {$i{-}2$};
\node[gauge] (npp) at (5.0,3.6)   {$i{+}2$};
\node[gauge] (n0)  at (0,5.0)     {$0$};
\node[flav]  (D)   at (0,-2.4)    {D6};
\node[circle,fill,inner sep=1.2pt] (xi) at (0,2.0) {};
\draw[->] (nm) to[bend left=16] node[above right=-1pt] {$A_-$} (n);
\draw[->] (n)  to[bend left=16] node[below left=-1pt] {$T_-$} (nm);
\draw[->] (np) to[bend right=16] node[above left=-1pt] {$A_+$} (n);
\draw[->] (n)  to[bend right=16] node[below right=-1pt] {$T_+$} (np);
\draw[->] (xi) -- node[right] {$\Xi$} (n);
\draw[->] (D)  -- node[right] {$\psi$} (n);
\draw[->] (nmm) to[bend left=14] (nm);
\draw[->] (nm)  to[bend left=14] node[left=2pt] {$a,b$} (nmm);
\draw[->] (np)  to[bend left=14] (npp);
\draw[->] (npp) to[bend left=14] node[right=2pt] {$a,b$} (np);
\draw[dashed,thick] (nmm) to[bend left=22] node[above left] {$\cdots$} (n0);
\draw[dashed,thick] (n0) to[bend left=22] node[above right] {$\cdots$} (npp);
\end{tikzpicture}
\caption{The framed quiver \eqref{eq:WframedAn} for one D6 on $C_i\subset A_n$. Node~$i$ and the D6 line form $U(2)$, with framing $\psi$ and neutral doublet $\Xi=(P,-\phi_-)$; $A_\mp=(a_{i-1},-Q_-),(b_i,Q_+)$ and $T_-=b_{i-1}$, $T_+=a_i$ join it to its neighbors, and the dashed lines are the rest of the affine cycle through node~0, which is a neighbor when $C_i$ is an end curve. The adjoints are not drawn; $\Delta=\phi_{i+1}-\phi_{i-1}$ couples through $\psi$, and in \eqref{eq:WframedA2mon} $T_+$ is replaced by $V_-$ in the coupling of $\Delta$.}
\label{fig:quiverAn}
\end{figure}
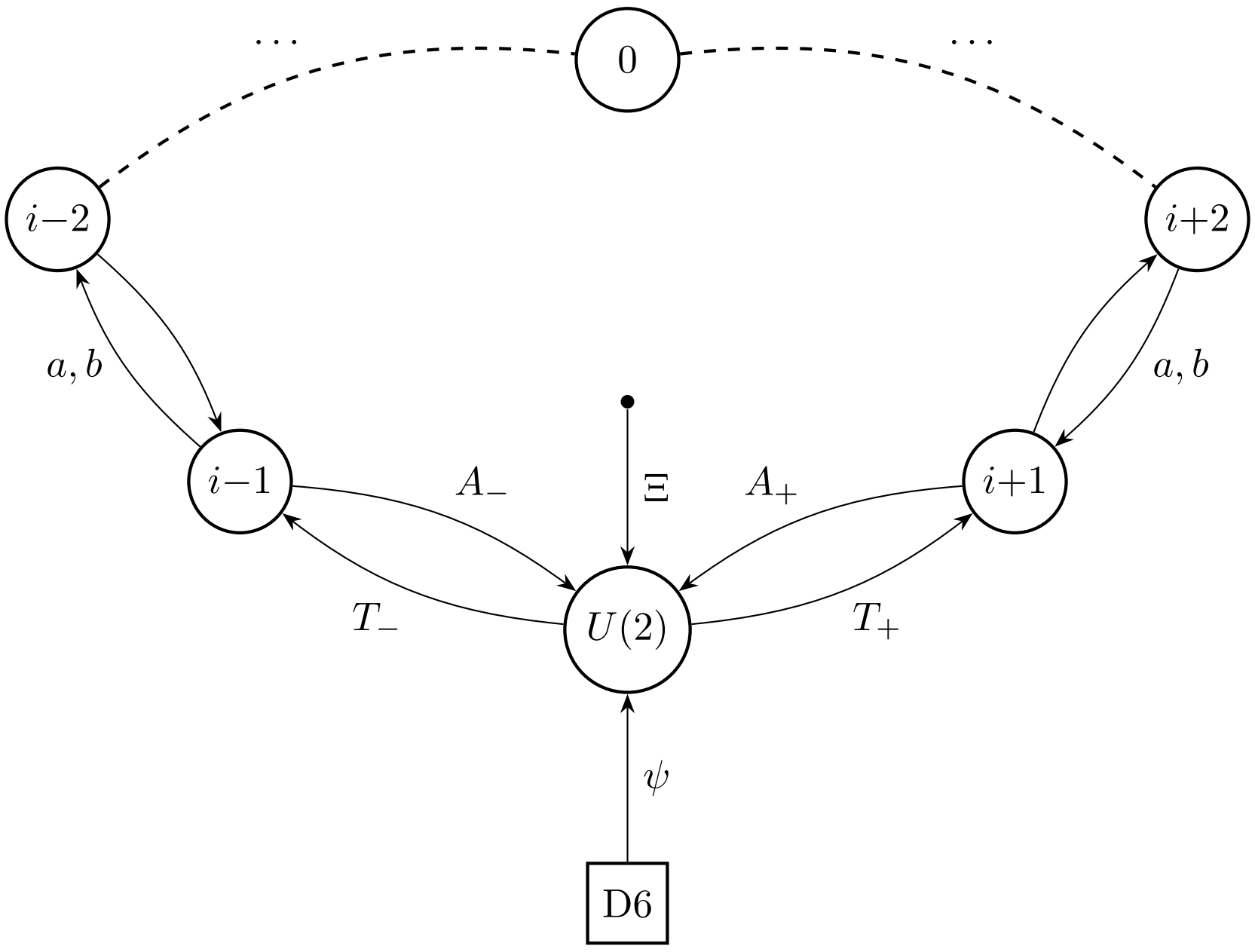

\paragraph{The framed theory.} As in \cref{sec:framedconstr}, node~$i$ and the D6 line combine into $\cW=\mathcal V_i\oplus L_F$ with gauge group $U(2)$ and framing $\psi$ (\cref{fig:quiverAn}). The arrows at node~$i$ form
\[
A_-=(a_{i-1},\,-Q_-),\qquad A_+=(b_i,\,Q_+),\qquad T_-=b_{i-1},\qquad T_+=a_i ,
\]
with $A_\mp\in\Hom(\mathcal V_{i\mp1},\cW)$ and $T_\mp\in\Hom(\Lambda^2\cW,\mathcal V_{i\mp1})$, together with the neutral doublet $\Xi=(P,-\phi_-)$, $\phi_-=\phi_i-\phi_{i-1}$. The new ingredient is the relative position $\Delta=\phi_{i+1}-\phi_{i-1}$ of the two neighbors, which couples through the framing:
\begin{equation}\label{eq:WframedAn}
W=-\det(\Xi,A_-)\,T_-+\det(\Xi+\Delta\,\psi,\,A_+)\,T_++\sum_{j\ne i-1,i}(\phi_j-\phi_{j+1})\,a_jb_j .
\end{equation}
In the gauge $\psi=(0,1)$ this is \eqref{eq:WasymAn}, with the stabilizer acting as \eqref{eq:epsactionAn}. The coupling $\Delta\psi$ is needed because the two node-$i$ couplings of \eqref{eq:WAn} involve the different differences $\phi_i-\phi_{i\mp1}$, and it is allowed with $\Delta$ neutral since, in the conventions of \cref{sec:framedN}, $\Xi$ and $\psi$ carry D6 flavor charge $-1$ and $T_+$ carries $+1$. For $n=1$, $\Delta\equiv0$ and \eqref{eq:WframedAn} reduces to \eqref{eq:Wframed} after $P\to-P$, since $\phi_-=-\phi$; with the present signs no flip is needed to match \eqref{eq:WasymAn}.

\paragraph{Framed realization for \texorpdfstring{$A_n$}{An}.} Take $\zeta_j>0$ for $1\le j\le n$ and $\zeta_0=-\sum_{j\ge1}\zeta_j$, with $\zeta_i$ the FI parameter of $U(2)$. Every classical vacuum of \eqref{eq:WframedAn} at $\sigma=0$ has $\Xi=0$, $\Delta=0$ and $\psi\neq0$, with both $A_\mp$ orthogonal to $\psi$, and the interacting Higgs quotient is the resolved $A_n$ surface $Y$.

To see this, we sum the $U(1)$ moment maps and the trace of the $U(2)$ moment map; all bifundamentals cancel and we find
\begin{equation}\label{eq:traceAn}
\|\Xi\|^2+\|\psi\|^2=\zeta_i+|T_-|^2+|T_+|^2 .
\end{equation}
The F-terms of the arrows away from node~$i$ set $a_j=b_j=0$ on every link across which the positions differ. Hence, if $\Delta\neq0$, there is a first such link $k$ on the arc of the cycle from $i+1$ to $i-1$, and the nodes $B=\{i+1,\dots,k\}$ before it form a block whose summed moment maps give $-\|A_+\|^2+|T_+|^2=\sum_{j\in B}\zeta_j$, while the remaining nodes $B'$ of the arc give $-\|A_-\|^2+|T_-|^2=\sum_{j\in B'}\zeta_j$. Exactly one of $B,B'$ contains node~0, and the sum over the other is positive.

Suppose first that $\Xi\neq0$. The F-terms of $A_-$ and $T_-$ give $T_-=0$ and $A_-\parallel\Xi$. If $\Delta=0$, those of $A_+$ and $T_+$ give $T_+=0$ and $A_+\parallel\Xi$, and the sum of the $U(1)$ moment maps gives $\|A_-\|^2+\|A_+\|^2=\zeta_i$, so that the $U(2)$ moment map in the direction of $\Xi$ is at least $\zeta_i+\|\Xi\|^2$, a contradiction. If $\Delta\neq0$ and $0\in B$, the block $B'$ gives $-\|A_-\|^2>0$. If $\Delta\neq0$ and $0\notin B$, then $T_+\neq0$, so $\Xi+\Delta\psi=0$, and the F-term of $\psi$ gives $A_+=0$; then $A_-$, $\Xi$ and $\psi$ are parallel, and the $U(2)$ moment map would be a matrix of rank one equal to a positive multiple of the identity. Hence $\Xi=0$, and $\psi\neq0$ by \eqref{eq:traceAn}.

Suppose next that $\Delta\neq0$. The F-terms of $A_+$ and $T_+$ give $T_+=0$ and $A_+\parallel\psi$. If $0\notin B$, the block $B$ gives $-\|A_+\|^2>0$. If $0\in B$, the block $B'$ gives $T_-\neq0$, the F-term of $\Xi$ gives $A_-=0$, and the $U(2)$ moment map is again of rank one. Hence $\Delta=0$. With $\Xi=0$, the trace of the $U(2)$ moment map and \eqref{eq:traceAn} give $\|A_-\|^2+\|A_+\|^2=\zeta_i+|T_-|^2+|T_+|^2$, which is the full eigenvalue in the direction orthogonal to $\psi$, so both $A_\mp$ are orthogonal to $\psi$.

In the holomorphic quotient we put $\psi=(0,1)$ and use the unipotent action to set $Q_\mp=0$. The remaining fields and F-terms are those of the abelian affine $A_n$ quiver, $a_jb_j=a_{j+1}b_{j+1}$, whose quotient in this chamber is $Y$. We have also checked this result numerically for $n\le4$; with one negative $\zeta_j$ the same search can find vacua with $\Xi\neq0$ and $\Delta\neq0$.

\paragraph{Effective levels and slopes.} Along the mobile direction the charged fields are $P$ and $\psi_{\mathrm{top}}$, of charge $+1$ at node~$i$ and real mass $r$, and $Q_\mp$, of charge $-1$ at nodes $i\mp1$ and real mass $-r$. The slopes of the effective FI parameters therefore jump by $(C\cdot N)_j$, the diagonal level does not jump, and
\begin{equation}\label{eq:qVAn}
q_j(V_\pm)=\mp k_j-\tfrac12(C\cdot N)_j ,
\end{equation}
with $k_j$ the mixed level of node~$j$ with the diagonal. For $n\ge2$ each neighbor now carries an odd number of fields of odd charge, so that $k_{i\mp1}\in\Z+\tfrac12$; this is the half-integrality of the average slopes in \cref{app:polytope}, since $(C\cdot N)_{i\mp1}=-1$.

\paragraph{The \texorpdfstring{$A_2$}{A2} example.} For $n=2$ and a D6 on $C_1$, the pattern $(N_1,N_2)=(1,0)$ of \cref{tab:A2}, we use toric coordinates $x_0,\dots,x_3$ with charges $(1,-2,1,0)$ and $(0,1,-2,1)$ under nodes 1 and 2, so that $C_1=\{x_1=0\}$ and
\[
a_0=x_0,\qquad b_1=x_2x_3,\qquad b_2=x_3,\qquad b_0=x_1x_2x_3,\qquad a_1=x_0x_1,\qquad a_2=x_0x_1x_2 .
\]
Both outgoing arrows of node~1 are proportional to $x_1$, so the flavor sector is the abelian GLSM of \cref{sec:benchmark} with $e$ replaced by $x_1$, and $V_+V_-=x_1$. For the levels $(k_1,k_2)=(0,\tfrac12)$, the average slopes implied by \cref{tab:A2}, with the orientation of $r$ reversed, \eqref{eq:qVAn} gives $V_+$ and $V_-$ the charges $(-1,0)$ and $(-1,1)$, and the toric invariants
\[
X=x_0V_+,\qquad Y=V_-x_2x_3,\qquad U=x_0V_-^2x_2,\qquad V=V_+x_2x_3^2
\]
satisfy $UV=XY^2$, which is \eqref{eq:a2mirrorSPP}. Their $U(1)_M$ invariants $YV$, $X^2U$ and $XY$ are the coordinates $\mathsf a,\mathsf b,\mathsf c$ of \cref{sec:ademirror}, with $\mathsf a\mathsf b=\mathsf c^3$, valid for $r<M$.

\paragraph{Sphere partition function and diagnosis.} With $k_{00}=-\tfrac12$, $k_{22}=\tfrac12$ and all other levels zero, the $S^3_b$ partition function reduces as in \cref{sec:mirror}: the $SU(2)$ sector confines, and the determinant integral is a flipped Fourier transform \eqref{eq:flippedSphere} whose phase cancels the Gaussians of the half-integral levels. A second use of \eqref{eq:flippedSphere} gives $U(1)$ with three flavor pairs whose masses are constrained as by
\[
W=XP_0Q_0+YP_1Q_1+XY\,P_2Q_2 ,
\]
rather than the probe of \cref{sec:ademirror}, in which the last two pairs couple to the same $Y$; we have checked both steps numerically. The reason is that, because of the half-integral levels, the bare diagonal monopoles $V_\pm$, of flux $\pm(1;1,0;1)$, carry the gauge charges of $T_\mp$, so that
\[
X=V_+\det(\psi,A_-),\qquad Y=V_-\det(\psi,A_+),\qquad V=V_+\det(\psi,A_+)\,b_2
\]
are operators, with $T_+=X\,V_-$ and $T_-=Y\,V_+$ on the mobile branch. The coupling $\Delta\det(\psi,A_+)T_+$ therefore carries an extra factor of $X$, the one in $XY\,P_2Q_2$, and the toric coordinate $U$ is not an operator of \eqref{eq:WframedAn}, since it would need a matter dressing of negative R-charge: the chiral ring is generated by $X$, $Y$, $V$ and $XU$, with $(XU)V=X^2Y^2$, which is the ring of the three-flavor theory above.

\paragraph{A monopole superpotential.} We therefore propose to replace $T_+$ by $V_-$, which has the same gauge charges, in the coupling of $\Delta$:
\begin{equation}\label{eq:WframedA2mon}
W=-\det(\Xi,A_-)\,T_-+\det(\Xi,A_+)\,T_++\Delta\,\det(\psi,A_+)\,V_-+\Delta\,a_2b_2 .
\end{equation}
The F-term of $\Delta$ gives $a_2b_2=-Y$, and $U=-V_-\det(\psi,A_-)\,a_2$, which in the toric parametrization of \eqref{eq:WframedAn} would be $XU$, now satisfies
\[
UV=-\big[V_+\det(\psi,A_-)\big]\big[V_-\det(\psi,A_+)\big]\,a_2b_2=XY^2 ,
\]
which is \eqref{eq:a2mirrorSPP}; for monopole fluxes up to $\pm2$ and dressings by up to four fields there are no further realizations of these coordinates. The sphere partition function of \eqref{eq:WframedA2mon} equals that of the probe of \cref{sec:ademirror}, as we have checked numerically. This comes at three costs. First, the monopole term is fixed by consistency rather than derived, as in~\cite{CMV}. Second, the vacuum analysis above no longer applies, since classically the F-term of $\Delta$ sets $a_2b_2=0$, and the $A_2$ surface arises instead as the $U(1)_M$ quotient of \eqref{eq:a2mirrorSPP}. Finally, $U(1)_M$ becomes $U(1)_{\mathrm{top}}$ combined with a rotation of $\Delta$, $a_2$ and $b_2$, so that the third target of \cref{sec:targets} holds only up to this rotation.

\paragraph{A change of frame.} The monopole term has a natural reading in the language of~\cite{CollinucciWebs}, where Hanany--Witten transitions of five-brane webs with seven-branes are implemented by changes of coordinate frame rather than of moduli. On the mobile branch $V_+V_-=x_1$, which plays the role of the relation $w_+w_-=z$ there, and $T_+=X\,V_-$. The new coupling is therefore $\Delta\det(\psi,A_+)\,T_+/X$, which has a pole along $X=0$ when written in the fields of \eqref{eq:WframedAn} and is regular when written with the monopole $V_-$, in the same way as $z/w_+=w_-$ clears the pole of a suspended five-brane in~\cite{CollinucciWebs}. In the mirror the same factor of $X$ is removed from the mass of the third flavor, $XY\to Y$. Reading the D6 sources as zeros minus poles, as in~\cite{CollinucciWebs}, the sources $2[X]+2[Y]$ of the three-flavor theory above, with $(XU)V=X^2Y^2$, thus become the sources $[X]+2[Y]$ of \eqref{eq:a2mirrorSPP}. This is an analogy at the level of frames and divisors, since our compact edge ends on trivalent junctions rather than on seven-branes, but it identifies the monopole term as the removal of one D6 sheet along $X=0$.

\paragraph{General \texorpdfstring{$A_n$}{An}.} For $2\le n\le5$, every $i$, and levels $\mp\tfrac12$ at nodes $i\mp1$, the monopoles $V_\pm$ again carry the gauge charges of $T_\mp$, and the bare monopole charges give the mobile geometry $UV=X^{\,i}\,Y^{\,n+1-i}$, with $i$ and $n+1-i$ D6 sources on $X=0$ and $Y=0$ in the exchanged reduction. For an end curve the analogous coupling of $\Delta\det(\psi,A_+)$ to $V_-$ reproduces this ring, up to the names of the generators, since the F-terms of the positions set all mesons on the arc from $i+1$ to $i-1$ equal to $Y$. For an interior curve it does not, and the natural two-sided coupling forces $X$ and $Y$ to have equal masses (\cref{sec:open}). To see where the two cases differ, we consider the theory \eqref{eq:WframedAn} without monopole term. For $n\le4$, monopole fluxes up to $\pm2$ and dressings by up to $n+2$ fields, exactly one of the toric generators $U$, $V$ fails to be an operator for an end curve, $U$ for $C_1$ and $V$ for $C_n$, while $XU$, respectively $YV$, is realized, so that a single pole has to be cleared. For an interior curve both $U$ and $V$ fail, while $XU$ and $YV$ are realized for $n=3$, and one of them within the search for $n=4$, so that poles along both $X=0$ and $Y=0$ have to be cleared. In the language of~\cite{CollinucciWebs} this is the situation of an s-rule violation, in which no frame clears all poles, and we expect that this is why no single coupling of the type \eqref{eq:WframedA2mon} works for interior curves.
\section{The mirror pair from the five-brane web}
\label{sec:twocircles}

In this section we relate the reduction studied so far to a second circle reduction of the same conifold, using the five-brane web description of the toric geometry.

\subsection{Three circles and three probe theories}
\label{sec:threecircles}
For the M2 probing the resolved conifold $X_3$, three circle actions will be useful (\cref{tab:frames}).
\begin{itemize}
\item $\chi=U(1)_M$, with weights $(0,0,1,-1)$ on $(z_1,z_2,u,v)$, fixes $C$ pointwise for $\zeta>0$. This is frame (a), which we have studied so far.
\item $\theta$, with weights $(0,1,0,-1)$, is the triholomorphic circle of $Y$. It fixes the non-compact curves $\{z_2=v=0\}$ and $\{z_1=u=0\}$, which give two D6-branes on $\{Y=0\}$ and $\{X=0\}$ separated by $\zeta$, in the invariant coordinates $X=z_1u$ and $Y=z_2v$ (the latter not to be confused with the surface $Y$). This is frame (b), the L-picture of~\cite{GukovTong} and~\cite[\S6.1]{BCC1}; the circle $(1,0,-1,0)$ of \cref{sec:secondcircle} is $-\theta$ up to gauge.
\item $\tau$ acts by translations of $\C_w$ after compactifying it to a cylinder, which is harmless in the infrared. This is frame (c), a D2 probing IIA on $X_3$, whose abelian theory is $\cN=2$ SQED with two flavors, $W=0$ and FI parameter $\zeta$, plus a free vector multiplet~\cite[\S3]{GukovTong}.
\end{itemize}

\begin{table}[htbp]
\centering\small\setlength{\tabcolsep}{4pt}
\begin{tabularx}{\textwidth}{@{}l>{\raggedright}X>{\raggedright}X>{\raggedright}p{20mm}>{\raggedright\arraybackslash}X@{}}
\toprule
frame & IIA background & D2 probe theory & $\zeta$ enters as & conifold coordinates are\\\midrule
(a), $\chi$ & $Y\times\C_w\times\R$; one D6 on $C\times\C_w$ & framed $U(1)\times U(2)$ theory (\cref{sec:framed}) & FI term & dressed monopoles $V_\pm z_a$\\\addlinespace
(b), $\theta$ & $\C^2\times\C_w\times\R$; two D6-branes, on $\{X=0\}$ and $\{Y=0\}$ & $U(1)$ with two flavor pairs, $W=Xp_1q_1+Yp_2q_2$ & real mass & $X,Y$ elementary, the other two monopoles\\\addlinespace
(c), $\tau$ & $X_3\times\R$; no D6 & SQED with two flavors, $W=0$ & FI term & mesons\\
\bottomrule
\end{tabularx}
\caption{The three IIA reductions of the M2 on $X_3\times\C_w$, labeled by the circle that is reduced. For each frame we list the IIA background, the probe theory on the D2, the role played there by the K\"ahler parameter $\zeta$ of the conifold, and how the four conifold coordinates appear as chiral operators. The topological symmetry of the probe is $U(1)_\chi=U(1)_M$ in (a), $U(1)_\theta$ in (b), and the $C$-field symmetry of~\cite{GukovTong} in (c).}
\label{tab:frames}
\end{table}

Any two of these circles span a torus. Since M-theory on a torus is IIB on a circle, and IIB S-duality is the modular transformation of the torus~\cite{Schwarz,Aspinwall95}, the chain ``T-dualize along one circle, S-dualize, T-dualize back'' exchanges two reductions; this is the ``M-theory flip'' of~\cite{GukovTong} (cf.~\cite{PorratiZaffaroni}). Two such pairs will play a role for us:
\begin{itemize}
\item the pair (b)--(c) uses the torus spanned by $\theta$ and $\tau$, and gives the mirror pair of~\cite{AHISS,dBHOY}, which we review in \cref{sec:benchmarkmirror} below;
\item the pair (a)--(b) uses $T^2_{\theta,\chi}$, the $\Omega$-preserving torus of the toric conifold, and relates the framed theory to the frame-(b) probe as a candidate mirror pair; this is the new link studied here.
\end{itemize}
The two circle reductions are weakly coupled in opposite regimes, $R_\chi\ll R_\theta$ in frame (a) and $R_\theta\ll R_\chi$ in frame (b). The geometric identification therefore only motivates an infrared comparison of the corresponding probe theories, and we carry out the protected partition-function comparison in \cref{sec:mirror}.

\paragraph{Asymptotics.} The Ricci-flat conifold metric is conical, so $\theta$ and $\chi$ grow at infinity, whereas the M-theory/IIB correspondence needs circles of finite asymptotic size. The brane pictures below are therefore local, or refer to a completion with finite circles at infinity. For $Y$ this is the two-center Gibbons--Hawking metric~\cite{GibbonsHawking} with $H=H_\infty+\sum_i\frac1{2|\vec r-\vec r_i|}$ and $H_\infty>0$, instead of the ALE value $H_\infty=0$. Infrared statements about the probe do not depend on this choice.

\subsection{The torus fibration and the five-brane web}
\label{sec:web}
\paragraph{Coordinates.} We use $\R^{1,2}_{012}\times\C_{34}\times\R_5\times Y$, with:
\begin{itemize}
\item $\C_{34}=\C_w$;
\item $x^5=r$, the moment map of $\chi$;
\item $x^6=\theta$, and $(x^7,x^8,x^9)$ the Gibbons--Hawking base of $Y$;
\item $x^{10}=\chi$, the M-theory circle.
\end{itemize}
Locally, $X_3$ is then a $T^2_{\theta,\chi}$ fibration over $B_4=\R^4_{5789}$.

\paragraph{Degeneration loci.} Over a torus-invariant curve whose two-cone is spanned by rays $v_i,v_j$, the cycle $v_j-v_i$ of the torus degenerates, and the curve projects to a line in the moment plane perpendicular to $v_j-v_i$~\cite{LeungVafa,AHK}. In the lattice of \cref{app:polytope} we have $\theta=(1,0)$ and $\chi=(0,1)$. For the conifold, with $\mu_\theta=|z_2|^2-|v|^2$ and $\mu_\chi=r$, the five curves are listed in \cref{tab:conifoldweb}.

\begin{table}[htbp]
\centering\small
\begin{tabular}{llll}
\toprule
curve & collapsing cycle & image in $(\mu_\theta,r)$ & IIB five-brane\\\midrule
$C=\{u=v=0\}$ & $\chi$ & $\mu_\theta\in[0,\zeta]$, $r=0$ & D5, internal edge\\
$\{z_2=v=0\}$ & $\theta$ & $\mu_\theta=0$, $r\ge0$ & NS5\\
$\{z_1=u=0\}$ & $\theta$ & $\mu_\theta=\zeta$, $r\le0$ & NS5\\
$\{z_1=v=0\}$ & $\theta-\chi$ & $\mu_\theta=\zeta+r$, $r\ge0$ & $(1,1)$\\
$\{z_2=u=0\}$ & $\theta-\chi$ & $\mu_\theta=r$, $r\le0$ & $(1,1)$\\
\bottomrule
\end{tabular}
\caption{Torus-invariant curves of the resolved conifold, with $\theta=(0,1,0,-1)$ and $\chi=(0,0,1,-1)$ on $(z_1,z_2,u,v)$. Charges are written as $(p,q)=(\text{D5},\text{NS5})$. They balance at each vertex; at the origin, $(0,1)+(1,0)+(-1,-1)=0$.}
\label{tab:conifoldweb}
\end{table}

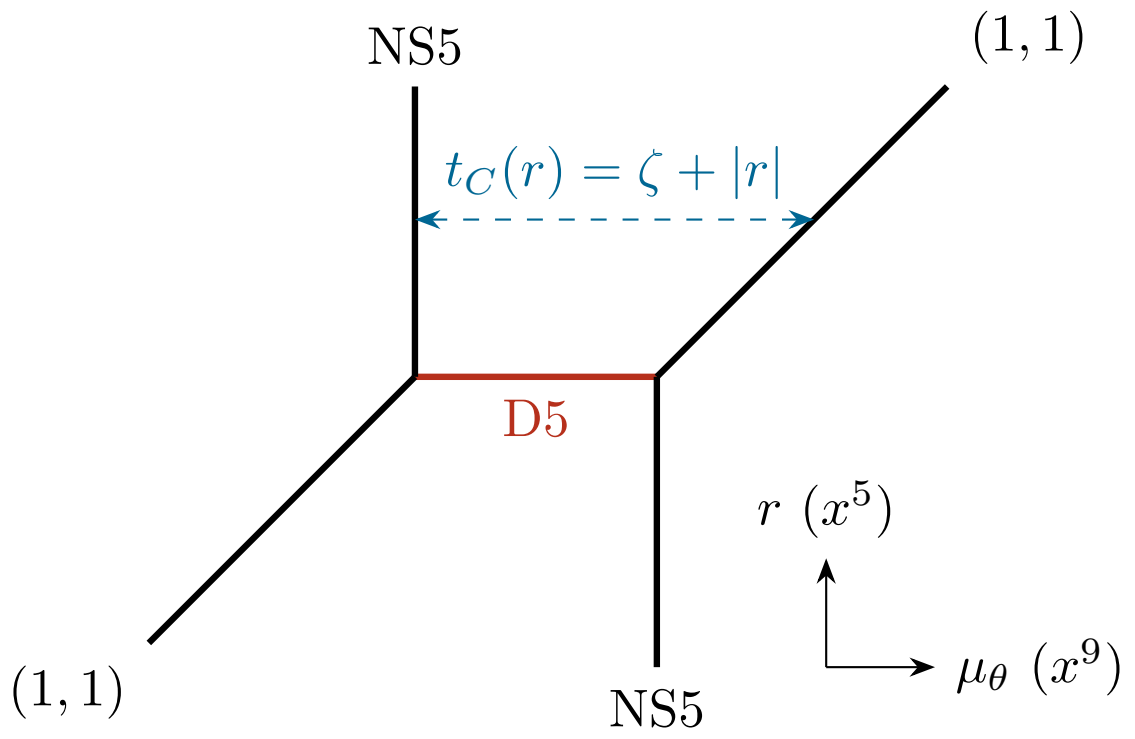
\begin{figure}[htbp]
\centering
\begin{tikzpicture}[>=Stealth,font=\small,scale=0.8]
\draw[->] (3.4,-2.4) -- (4.3,-2.4) node[right] {$\mu_\theta\ (x^9)$};
\draw[->] (3.4,-2.4) -- (3.4,-1.5) node[above] {$r\ (x^5)$};
\draw[very thick,BrickRed] (0,0) -- node[below] {D5} (2,0);
\draw[very thick] (0,0) -- (0,2.4) node[above] {NS5};
\draw[very thick] (2,0) -- (2,-2.4) node[below] {NS5};
\draw[very thick] (2,0) -- (4.4,2.4) node[above right] {$(1,1)$};
\draw[very thick] (0,0) -- (-2.2,-2.2) node[below left] {$(1,1)$};
\draw[<->,dashed,MidnightBlue] (0,1.3) -- node[above] {$t_C(r)=\zeta+|r|$} (3.3,1.3);
\end{tikzpicture}
\caption{The $(p,q)$ web of the resolved conifold in the $(\mu_\theta,r)$ plane (\cref{tab:conifoldweb}). The wrapped D6 becomes the internal D5 edge of length $\zeta$ at $r=0$, the $\theta$-degenerations become NS5 legs, and the mixed degenerations become $(1,1)$ legs. At height $r$ the legs bounding the probe region are separated by $t_C(r)$, so that the bending of the web is the slope jump of \cref{sec:circle}.}
\label{fig:web}
\end{figure}

\paragraph{The web.} T-duality along $\theta$ maps $\theta$-degenerations to NS5-branes~\cite{OoguriVafa}. Strictly speaking, the Buscher rules~\cite{Buscher} give a smeared H-monopole, and the NS5-brane is localized on the dual circle only after worldsheet instanton corrections~\cite{GHM,TongNS5}. The $\chi$-degeneration, i.e.\ the wrapped D6, becomes a D5-brane, while the mixed degenerations become $(1,1)$ five-branes. The result is the $(p,q)$ web of the conifold~\cite{AHK,LeungVafa}, shown in \cref{fig:web}, which consists of
\begin{itemize}
\item an internal D5 of length $\zeta$ along $x^9$ at $r=0$;
\item two NS5 legs along $x^5$ and two $(1,1)$ legs along the diagonals of the $(x^5,x^9)$ plane;
\item all five-branes along $01234$, localized at one point of $(y,x^7,x^8)$ (\cref{sec:junction}).
\end{itemize}
The image of the D6 is thus a finite D5 segment ending on two trivalent junctions, and each NS5 image bends into a $(1,1)$ five-brane on the other side of the D5. At height $r$ the two legs bounding the probe region are separated by $t_C(r)=\zeta+|r|$, as in \eqref{eq:tconifold}. In other words, the bending of the web is the slope jump of \cref{sec:circle}, and the toric check of \cref{app:polytope} is the statement that the web is balanced.

The M2 is a codimension-two defect, at a point of $\C_w$, of the 5d theory on $01234$ engineered by $X_3$, and its IIB image is a D3 along $012y$ wrapping the dual circle $S^1_y$. Each D3--five-brane pair has four relative ND directions; the web preserves eight supercharges, and the D3 preserves half of them, which gives 3d $\cN=2$, as for an M2 on a Calabi--Yau threefold times $\C$. In \cref{tab:branes} we follow each object through the duality chain from frame (a) to frame (b).

\begin{table}[htbp]
\centering\footnotesize\setlength{\tabcolsep}{3pt}
\begin{tabularx}{\textwidth}{@{}>{\raggedright}p{1.55cm}>{\raggedright}X>{\raggedright}X>{\raggedright}X>{\raggedright}X>{\raggedright\arraybackslash}X@{}}
\toprule
object & M-theory & IIA (a) & IIB ($T_\theta$) & IIB$'$ ($S$) & IIA (b) ($T_y$)\\\midrule
mobile probe & M2: $012$ & D2: $012$ & D3: $012y$ & D3: $012y$ & D2: $012$\\
$\hS_1$ & M5 on $012\times L_r$ & D4: $012+E$ & D3: $012$ and an $x^9$ segment & the same D3, now ending on a D5 and a $(-1,1)$ leg & D4 on $012$ times a disc from a D6 to the $\chi$-axis\\
$\hS_0$ & M5 of opposite orientation on $012\times L_r$, with one unit of M2 charge & anti-D4: $012+E$, with D2 charge & D3: segment with one turn around $S^1_y$ & the same & D4 disc with D2 charge\\
wrapped D6 & $\chi$ degenerates on $C$ & D6: $01234+E$, $\mathcal F=0$ & D5: $01234\,9$, segment at $x^5=0$ & NS5$'$: $01234\,9$ & segment of the $\chi$-axis between the D6s\\
$\theta$-legs & $\theta$ degenerates & Gibbons--Hawking centers & NS5: $01234\,5$, half-lines & D5: $01234\,5$ & D6 on $\{X=0\}$, $\{Y=0\}$\\
$(\theta-\chi)$-legs & $\theta-\chi$ degenerates & the same centers, with shifted $C_1$ holonomy & $(1,1)$: $01234$ and a diagonal of $(x^5,x^9)$ & $(-1,1)$ & half-lines of the $\chi$-axis\\
\bottomrule
\end{tabularx}
\caption{Branes through the frames of the chain (a)$\to$(b). In both IIB frames all five-branes sit at one point of $(y,x^7,x^8)$ (\cref{sec:junction}), and $L_r$ is the lens space of \cref{sec:lens}.}
\label{tab:branes}
\end{table}

\subsection{The second reduction and the conifold mirror pair}
\label{sec:benchmarkmirror}
\paragraph{From (a) to (b).} Let us now follow the web to the second reduction. Composing $T_\theta$, $S$ and $T_y$ maps frame (a) to frame (b) as follows:
\begin{itemize}
\item the NS5 legs become D5-branes along $01234\,5$ and then D6-branes, on $\{Y=0\}$ at $\mu_\theta=0$ and on $\{X=0\}$ at $\mu_\theta=\zeta$;
\item the D5 edge becomes an NS5$'$ along $01234\,9$ and then the segment $\mu_\theta\in[0,\zeta]$ of the $\chi$-fixed axis $X=Y=0$, i.e.\ a Kaluza--Klein monopole core for $x^{6'}=\chi$ with base $(x^5,x^7,x^8)$;
\item the $(1,1)$ legs become the two half-lines of that axis beyond the D6-branes, whose $C_1$ holonomy differs by one unit because each D6 is pierced by the axis.
\end{itemize}
The original ALE geometry thus becomes the dual D6 sources, while the original wrapped D6 becomes a geometric degeneration. For the conifold the result is the frame-(b) background of \cref{tab:frames}, with chiral flavors in the sense of~\cite{BCC1}.

Read in IIB$'$, the mobile D3 ends on the NS5$'$ from both sides, which gives one $U(1)$ with the neutral bifundamental, and it crosses the two D5 legs, which gives two flavors. The half-line structure of the legs, together with the Wilson line along $S^1_y$, combines the transverse positions into the holomorphic masses $X$ and $Y$.

\paragraph{The conifold mirror pair.} At $\zeta=0$, with $X=\phi+w$ and $Y=\phi-w$, the frame-(b) theory has
\[
W=(\phi+w)p_1q_1+(\phi-w)p_2q_2,\qquad \mathcal T\widetilde{\mathcal T}=(\phi+w)(\phi-w)
\]
on its Coulomb branch, which is the conifold after a linear change of variables. Its mirror is frame (c), $\cN=2$ SQED with two flavors and $W=0$~\cite{AHISS,dBHOY,GukovTong}, whose mesons satisfy $M_{11}M_{22}-M_{12}M_{21}=0$, with
\[
M_{11}\leftrightarrow X,\qquad M_{22}\leftrightarrow Y,\qquad M_{12},M_{21}\leftrightarrow \mathcal T,\widetilde{\mathcal T} .
\]
Both theories have extra branches at $\zeta=0$:
\begin{itemize}
\item in (b), the Higgs branch spanned by $q_1p_2$ and $q_2p_1$, whose product vanishes by the F-terms; it describes the D2 dissolved at the intersection of the two D6-branes~\cite{GukovTong};
\item in (c), the two Coulomb cones $v_\pm$, which map to $q_1p_2$ and $q_2p_1$~\cite{GukovTong}; they describe the fractional D2-branes of the singular conifold separating along the transverse line.
\end{itemize}
These branches are lifted by the real mass in (b) and by the FI parameter in (c). In any case they sit at the singular point $\zeta=0$, outside the chamber $\zeta_\cW>0$ in which frame (a) applies (\cref{sec:framedstatus}).

\paragraph{Related constructions.} Frame (c) is the presentation used in~\cite{CMV}, where D2-branes probe compound Du Val threefolds through a Higgs field $\Phi(w)$ that deforms the affine quiver by polynomial and monopole superpotentials, while the T--S--T chain for D2-branes probing D6-branes, including T-brane data, is that of~\cite{CGSV,CGV}. The new element here is a compact internal edge of the web, namely the wrapped D6.

\subsection{The junction, the bundle and the \texorpdfstring{$B$}{B}-field}
\label{sec:junction}
We now look more closely at the internal edge of the web. Write $E(r)\subset Y(r)$ for the exceptional curve of the reduced surface at height $r$, and $E=E(0)$, the curve $C$ of \cref{sec:conifoldred}. Let the D6 be $\Ds=i_*\cO_C(m)\boxtimes\cO_{\C_w}[1]$, and let $b=\frac1{2\pi}\int_EB$. A brane on $C$ with sheaf $i_*\cO_C(m)$ carries worldvolume flux $\frac1{2\pi}\int_EF=m+1$, since the sheaf is the bundle twisted by $K_C^{1/2}$; this flux is the D2 charge $\operatorname{ch}_2=m+1$ of \cref{sec:complex}.

\paragraph{Aligned D6.} The following conditions are equivalent:
\begin{enumerate}
\item $\Ds$ preserves the supersymmetry of the regular D2;
\item the gauge-invariant flux $\mathcal F=F-B$ on $E$ vanishes, i.e.\ $m+1=b$;
\item the T-dual D5 is a straight segment along $x^9$ at one point of $S^1_y$, joining the two NS5 images.
\end{enumerate}
For a supersymmetric M-theory background with $G_4=0$ these conditions hold. Then $b\in\Z$, and all five-branes of the web sit at one point of $S^1_y$. In the labels of \cref{sec:complex} ($m=0$) the condition is $b=1$, or $b=0$ after twisting $\hS_1$, $\hS_0$ and $\Ds$ by $\cO(-1)$.

Let us now derive these statements. For (1)$\Leftrightarrow$(2), we normalize $Z(\cO_p)=1$, so that $Z_Y(i_*\cO_C(m))=(m+1-b)-it$, and use the same convention on $\C_w$, so that $\cO_{\C_w}$, a curve of area $A$ without flux, has $Z(\cO_{\C_w})=-iA$. The central-charge density of $\Ds=i_*\cO_C(m)\boxtimes\cO_{\C_w}[1]$ is then
\[
Z(\Ds)=-\big[(m+1-b)-it\big](-iA)=tA+i(m+1-b)A .
\]
It is aligned with $Z(\cO_p)=1$ iff $m+1-b=0$, and then $Z(\Ds)=tA>0$. Without the shift $[1]$ the density would be $-tA$, anti-aligned with $Z(\cO_p)$, in agreement with the shift fixed in \cref{app:twist}.

For (2)$\Leftrightarrow$(3), the T-dual position is $y=2\pi\alpha'A_\theta$. Hence the offset of the D5 between its endpoints, measured relative to the NS5 images, which are separated by $b$ along $S^1_y$, is $\frac1{2\pi}\int_E\mathcal F=m+1-b$. A nonzero offset tilts the segment in the $(x^9,y)$ plane, which relative to the planar web is a rotation in a single plane and preserves no supercharge in common with the D3 along $y$.

Finally, the D6 lifts to Taub--NUT~\cite{Townsend,WittenM}, and its gauge field descends from $C_3$ on the normalizable harmonic two-form, so that $G_4=0$ gives $\mathcal F=0$.

\paragraph{Fractional branes at the aligned point.} Take $\hS_1=i_*\cO_C(m)$, which shares the bundle of $\Ds$, and $\hS_0=i_*\cO_C(m-1)[1]$; this is the basis of \cref{sec:complex} up to an overall twist. At $b=m+1$ we then have
\begin{equation}\label{eq:Zfrac}
Z(\cO_p)=1,\qquad Z(\hS_1)=-it,\qquad Z(\hS_0)=1+it .
\end{equation}
For $t>0$ the three phases are distinct, so $\cO_p$ lies on no wall for this decay, and the pair lies above threshold by $t+\sqrt{1+t^2}-1>0$. In the chamber $t>0$ the constituents are therefore neither mutually BPS nor BPS with the D2, and recombination is energetically favored. As $t\to0$ with $b\in\Z$, on the other hand, we find $Z(\hS_1)\to0$, which is the singular conformal field theory point rather than the orbifold point $b=\frac12$, and the fractional decomposition degenerates instead of splitting the D2 into two halves.

\paragraph{IIB images.} Under $T_\theta$ the constituents become D3 segments, as in~\cite{DasguptaMukhi}:
\begin{itemize}
\item $\hS_1$ becomes a D3 along $012$ and the segment of $x^9$ between the two legs at height $r$, at the common point of $S^1_y$. Its length is $t_C(r)$, and its $y$-extent is $\mathrm{Re}\,Z(\hS_1)=0$.
\item $\hS_0$ becomes a D3 with the opposite $x^9$ orientation that winds once around $S^1_y$, since $\mathrm{Re}\,Z(\hS_0)=1$.
\end{itemize}
Their sum is a closed D3 wrapping $S^1_y$ once, which can leave the web; this is recombination into the mobile D3. The $\hS_1$ segment, on the other hand, is parallel to the D5 edge, with two relative ND directions ($x^{3,4}$), at every separation in $x^5$, which is the IIB form of the non-BPS $\hS_1$--D6 sector of \cref{sec:mechanism,sec:parallel}. With the mobile D3, the same segment meets at a right angle in a single plane.

\paragraph{Charges and moves.} The Page D2 charges of $(\hS_1,\hS_0)$ are $(m+1,-m)$ and the Maxwell charges at $b=m+1$ are $(0,1)$, so the identification of $U(1)_M$ depends on this convention only through the topological symmetry of the relative $U(1)$, which is invisible on the geometric branch, where $U(1)_s$ is Higgsed. No Hanany--Witten moves are needed, since the five-branes share the three transverse directions $(y,x^7,x^8)$ and the large gauge transformation $(b,m)\to(b+1,m+1)$ only relabels turns around $S^1_y$.

\paragraph{The $\hS_1$--D6 tachyon at the aligned point.} The grading allows us to make the spectrum \eqref{eq:S0D6spectrum} of \cref{sec:parallel} quantitative. A class of degree $p$ from $A$ to $B$ gives a state with $\alpha'm^2=\tfrac12\big(p-1+\varphi(B)-\varphi(A)\big)$, where $\varphi$ is the phase of the central charge in units of $\pi$~\cite{Douglas}. At the aligned point $\varphi(\hS_1)=-\tfrac12$, from $Z(\hS_1)=-it$ in \eqref{eq:Zfrac}, and $\varphi(\Ds)=0$ since the D6 is aligned. Then $\varepsilon\in\Ext^0(\hS_1,\Ds)$ and $P\in\Ext^1(\Ds,\hS_1)$ both give $\alpha'm^2=-\tfrac14$ for every $t>0$, which is \eqref{eq:S0D6spectrum} at $\Delta r=0$. Both orientations of the $\hS_1$--D6 string are therefore tachyonic, and it is the cones that distinguish the end points:
\begin{itemize}
\item for the physical pair $\hS_1+\Ds$, the charge-conserving end point is the cone \eqref{eq:coneP} on $P$, of class $[\Ds]+[\hS_1]$: the D6 with the $S_1$ charge dissolved into it as flux;
\item the cone \eqref{eq:cone} on $\varepsilon$ has class $[\Ds]-[\hS_1]$, and is the end point for $\Ds$ together with the anti-brane $\hS_1[1]$, for which $\varepsilon$ is a degree-one class.
\end{itemize}

\section{Sphere partition functions of the mirror pair}
\label{sec:mirror}

In this section we test the proposed mirror relation between the two probe theories of \cref{sec:twocircles} by comparing their squashed-sphere partition functions.

\subsection{The two conifold probes}
\label{sec:secondcircle}
We use the two reductions of \cref{sec:twocircles}, with $u,v$ the fiber coordinates of the small resolution. Frame (a) reduces along $\chi$, while frame (b) reduces along the circle of weights $(1,0,-1,0)$ on $(z_1,z_2,u,v)$, which is $-\theta$ up to the GLSM gauge action. Its invariant coordinates are $X=z_1u$ and $Y=z_2v$, and its two D6-branes lie on $\{X=0\}$ and $\{Y=0\}$, separated along the moment-map direction by the resolution parameter.

Frame (b) has a level-zero $U(1)$ vector multiplet, two pairs $(p_i,q_i)$ of charges $(+1,-1)$, and neutral chirals $X,Y,Z$. Its superpotential and mobile monopole relation are~\cite[\S3]{GukovTong}\cite[\S6.1]{BCC1}
\[
 W_b=Xp_1q_1+Yp_2q_2,\qquad \mathcal T\widetilde{\mathcal T}=XY .
\]
In the conventions where $u=V_+$ and $v=V_-$, the coordinate map is
\begin{equation}\label{eq:framemap}
 X=z_1V_+,\quad Y=z_2V_-,\quad
 \mathcal T=z_1V_-,\quad \widetilde{\mathcal T}=z_2V_+,\quad Z=\Phi .
\end{equation}
Thus in frame (a) all four conifold coordinates are dressed monopoles, whereas in frame (b) $X,Y$ are elementary and $\mathcal T,\widetilde{\mathcal T}$ are monopoles. The partition function below tests this map with the real masses and FI parameters turned on.

\subsection{Localization conventions}
\label{sec:sphere}
We work on $S^3_b$ with radius set to one, with $\omega_1=ib$, $\omega_2=i/b$ and $\omega=(\omega_1+\omega_2)/2$, and we write $G(u)=\Gamma_h(u;\omega_1,\omega_2)$. A chiral of real mass $m$ and trial R-charge $R$ enters through $u=m+\omega R$, so that a chiral of gauge weight $\rho$ contributes $G(u+\rho(\sigma))$. We also use $G(u)G(2\omega-u)=1$ and the FI kernel $e^{2\pi i\eta\sigma}$; the Weyl factor of $U(2)$ is $1/2$, and all dynamical Chern--Simons levels in this comparison are zero. Finally, we divide out the identical free-chiral determinant of $\Phi=Z$ on both sides~\cite{HHL}.

The two identities we need are the $SU(2)$ four-doublet confining integral and the Fourier transform of a flipped pair~\cite[\S4]{AmaritiSConfinement}\cite[eq.~(6)]{BozkurtGahramanov}:
\begin{align}
 \frac12\int_{\R}\dd x\,
 \frac{\prod_{i=1}^4G(\tau_i+x)G(\tau_i-x)}{G(2x)G(-2x)}
 &=G\!\left(2\omega-\sum_i\tau_i\right)\prod_{i<j}G(\tau_i+\tau_j),
 \label{eq:SUSphere}\\
 \int_{\R}\dd x\,e^{2\pi i jx}\,
 G(\mu+x)G(\nu-x)G(2\omega-\mu-\nu)
 &=e^{\pi i j(\nu-\mu)}G\!\left(\omega-\tfrac{\mu+\nu}{2}+j\right)
 G\!\left(\omega-\tfrac{\mu+\nu}{2}-j\right).
 \label{eq:flippedSphere}
\end{align}
The phase in the second identity comes from shifting $x$ by $(\mu-\nu)/2$ in the symmetric Fourier transform. In three dimensions the confinement identity holds without a balancing condition on the doublet masses, and its first factor is the confined monopole.

\subsection{Evaluating both sides}
\paragraph{Frame (a): confinement.} Let us begin with frame (a). The $U(1)_0$ Cartan variable is $a$, and we write the $U(2)$ eigenvalues as $s/2\pm x$, so that $s$ is the determinant Cartan variable and the change of variables has unit absolute Jacobian. We assign complex masses $\alpha_1,\alpha_2,\alpha_\Xi,\alpha_\psi$ to $A_2,A_1,\Xi,\psi$, respectively, following the $z_1,z_2$ ordering of \eqref{eq:framemap}. The masses in the four-doublet integral are then
\[
 \tau=(s/2+\alpha_1-a,\ s/2+\alpha_2-a,\ s/2+\alpha_\Xi,\ s/2+\alpha_\psi).
\]
The remaining factors are the two chirals in $\det^{-1}$, with arguments $2\omega-\alpha_\Xi-\alpha_i+a-s$, and the FI factor $e^{2\pi i(\zeta_0 a+\zeta_\cW s)}$. Multiplying these factors by the integrand of \eqref{eq:SUSphere} and integrating over $s,a$ gives the full normalized three-variable localization integral.

After applying \eqref{eq:SUSphere}, the two $T_i$ determinants cancel the two $\Xi A_i$ meson determinants, which is the reflection identity for the mass terms in the confined superpotential. The remaining mesons are $A_2\psi,A_1\psi,A_1A_2,\Xi\psi$, and the confined monopole couples to $(A_1A_2)(\Xi\psi)$, the surviving term of the Pfaffian. With $\sigma_c=s-a$, we define
\begin{equation}\label{eq:framedmassmap}
 \eta=\zeta_\cW,\qquad j=\zeta_0+\zeta_\cW,\qquad
 m_{z_i}=\alpha_i+\alpha_\psi,\qquad
 \beta=\omega-\tfrac12(\alpha_1+\alpha_2+\alpha_\Xi+\alpha_\psi),\qquad f_\pm=\beta\pm j .
\end{equation}
Here $m_{z_i}$ are mass offsets of the positive-charge conifold coordinates. The two meson arguments depending on $a$ are $\mu+a$ and $\nu-a$, with $\mu=\sigma_c+\alpha_\Xi+\alpha_\psi$ and $\nu=\sigma_c+\alpha_1+\alpha_2$, while the confined monopole has argument $2\omega-\mu-\nu$. Thus \eqref{eq:flippedSphere} gives
\begin{align}
 \mathcal I(\eta;m_{z_1},m_{z_2},f_+,f_-)
 &=\int_{\R}\dd \sigma_c\,e^{2\pi i\eta \sigma_c}
 \biggl[\prod_{i=1}^2G(\sigma_c+m_{z_i})\biggr]\,G(-\sigma_c+f_+)G(-\sigma_c+f_-),
 \label{eq:conifoldSphere}\\
 Z_a&=e^{\pi i j(\alpha_1+\alpha_2-\alpha_\Xi-\alpha_\psi)}\,\mathcal I .
 \label{eq:frameaSphere}
\end{align}
The four arguments are those of the $(1,1,-1,-1)$ conifold GLSM, and on the geometric FI slice $j=0$ the phase in \eqref{eq:frameaSphere} is one.

\paragraph{Frame (b): Fourier transform.} We now turn to frame (b), whose FI parameter we call $\xi$. Its charged pair $i$ has masses $H_i/2\pm d_i$, with the gauge variable $\sigma$ entering as $\pm\sigma$, while by $W_b$ the corresponding neutral field has mass $2\omega-H_i$; we set $h_i=\omega-H_i/2$. The normalized partition function is then the integral, with FI factor $e^{2\pi i\xi\sigma}$, of the product of the two functions
\[
 G(2\omega-H_i)\,
 G(H_i/2+\sigma+d_i)\,G(H_i/2-\sigma-d_i).
\]
Using the inverse transform of \eqref{eq:flippedSphere} for each pair, the convolution theorem gives $v_1+v_2=\xi$. With $v_1=\xi/2+u$, $v_2=\xi/2-u$ the remaining integrand contains $G(h_i+v_i)G(h_i-v_i)$ and the phase $e^{-\pi i\xi(d_1+d_2)+2\pi i(d_2-d_1)u}$. This is \eqref{eq:conifoldSphere} after the shift $u=\sigma_c+\delta$, with
\begin{equation}\label{eq:ellipsoidmap}
 \begin{split}
 2h_1&=m_{z_1}+f_+,\qquad 2h_2=m_{z_2}+f_-,\qquad \eta=d_2-d_1,\\
 \xi&=\tfrac12(m_{z_1}-m_{z_2}-f_++f_-),\qquad
 \delta=\tfrac14(m_{z_1}+m_{z_2}-f_+-f_-).
 \end{split}
\end{equation}
Consequently,
\begin{equation}\label{eq:framebSphere}
 Z_b=e^{-\pi i\xi(d_1+d_2)+2\pi i\eta\delta}\,\mathcal I .
\end{equation}
\paragraph{Comparison.} The two neutral masses match $X=z_1V_+$ and $Y=z_2V_-$, while the monopole masses $h_1+h_2\pm\xi$ match the other two products in \eqref{eq:framemap}, and the framed FI parameter maps to the relative real mass $d_2-d_1$. This exchange of FI parameters and real masses, together with the exchange of elementary and monopole operators in \eqref{eq:framemap}, is the characteristic signature of three-dimensional mirror symmetry. For the real deformations in the trial-R chamber below, the two prefactors in \eqref{eq:frameaSphere} and \eqref{eq:framebSphere} are phases, and they are the background contact terms in the displayed convention. We have checked \eqref{eq:SUSphere}, \eqref{eq:flippedSphere}, \eqref{eq:frameaSphere} and \eqref{eq:framebSphere}, including the phases, by direct numerical integration at $b=1$, using the ancillary script \texttt{sphere-check.py}. The agreement is at relative precision $\sim10^{-11}$ for \eqref{eq:SUSphere}, \eqref{eq:flippedSphere} and \eqref{eq:framebSphere}, and $\sim10^{-5}$ for \eqref{eq:frameaSphere}, where it is limited by the integration grid and improves as the grid is refined.

\paragraph{Convergence and scope.}
A common domain for the calculation is given by
$R_{A_i}=R_\psi=1/5$, $R_\Xi=3/5$, and $R_{T_i}=6/5$ with real masses and FI parameters. Then all four conifold determinants have trial R-charge $2/5$, both $\xi$ and $\delta$ are real, and no contour shift off the real axis is needed. For the framed integral let $\mathcal A=\sum_{i=1}^2|w_i-a|$, $\mathcal B=\sum_{i=1}^2|w_i|$, $\mathcal D=|w_1-w_2|$, and $\mathcal L=|a-w_1-w_2|$, where $w_i$ are the $U(2)$ eigenvalues. The homogeneous decay exponent, in units of $\pi(b+b^{-1})$, is $\frac45\mathcal A+\frac35\mathcal B-\frac15\mathcal L-\mathcal D$. Since $\mathcal L\le(\mathcal A+\mathcal B)/2$ and $\mathcal D\le\min(\mathcal A,\mathcal B)$, it is strictly positive away from the origin. Both flipped-pair Fourier kernels also decay exponentially in this domain, and the identities extend in the masses by analytic continuation with the corresponding contours. This calculation therefore compares the complete single-D6 ellipsoid integrals for the stated backgrounds.
\section{Compact \texorpdfstring{$A_n$}{An} cycles on the mirror side}
\label{sec:ademirror}

In this section we apply the circle exchange of \cref{sec:twocircles} to D6-branes wrapping compact curves of an $A_n$ surface. We first derive the charge rule that the exchange imposes on the five-brane web, and then work out the exchanged geometry, which is the geometric side of the mirror description, in an $A_2$ example.

\subsection{The charge rule}
\paragraph{The transverse flavor as a check.}
Let us begin with the familiar non-compact case. In the circular Hanany--Witten setup, take the color D3 along $012y$, the NS5 along $012345$, and a flavor D5 along $012789$. With the D5 at a point of an NS5 interval, D3--D5 strings give one fundamental hypermultiplet at that node, whose mass triplet is given by the separation in $345$. T-duality along $y$ turns the D5 into a D6 on $012\times Y$, wrapping the entire Taub--NUT/ALE surface $Y$, so that the D5 position on the circle specifies the D6 connection and its interval determines the framing of the fractional node~\cite{HananyWitten,WittenTN}. This gives the ordinary $\cN=4$ framed quiver, and it also fixes the orientations used below. Note that the D5 dual to a D6 wrapping all of $Y$ spans $789$ and is pointlike in $345$, so it is not part of the five-brane web, all of whose branes span $01234$. The D5 dual to a D6 on a compact curve, on the other hand, spans $01234\,9$ and is an internal edge of the web.

\paragraph{The compact wrapping in the web.}
Now take $Y$ of type $A_n$, and write $C_i$, $1\le i\le n$, for the simple curves ordered along the Gibbons--Hawking axis, so that each $C_i$ is the $\theta$-circle over a segment in that axis. At $r=0$ we put $N_i$ aligned D6-branes on $C_i\times\C_w$. We work locally in the toric, fluxless-lift setting of \cref{sec:twocircles,sec:junction}, with vanishing gauge-invariant flux on each D6 and a common lift of the positions on the dual circle. Under $T_\theta$, a wrapped D6 becomes a finite D5 edge along the Gibbons--Hawking base segment, with common directions $01234$, and a mobile D3 along $012y$ can meet this edge along its interior. Since the edge carries $N_i$ units of D5 charge and transfers that charge between the two legs at its ends, the relevant S-duality is that of the entire charge-balanced web~\cite{LeungVafa,AHK}.

In a local chamber with distinct ordered centers, let $z_j(r)$, $j=0,\ldots,n$, be the leg positions in the moment coordinate $z=\mu_\theta$. We use the integral affine coordinates and orientations of \cref{sec:web}, in which a leg with slope $s_j=\dd z_j/\dd r$ has charge $(p,q)=(s_j,1)$ when oriented toward increasing $r$. For compact stacks over one wall, with no relative D6 sources there, balance at center $j$ gives
\begin{equation}
\label{eq:mirror-web-jump}
 s_j^+-s_j^-=N_j-N_{j+1},\qquad N_0=N_{n+1}=0 .
\end{equation}
Here the D5 charges pointing out of the vertex to the right and left in $z$ are $N_{j+1}$ and $-N_j$. With $t_i=z_i-z_{i-1}$, this gives
\[
 \Delta t_i'=2N_i-N_{i-1}-N_{i+1}=(C_{A_n}N)_i .
\]
This recovers the slope jump of \cref{sec:circle}. The wrapped multiplicities therefore determine the change across the wall. However, in order to predict the mirror sources one must also specify the incoming charges in the chosen circle basis: the average relative slopes encode flux levels, and a common shear of all leg slopes changes the circle marking unless the reduction circle is transformed with it.

\subsection{The exchanged geometry}
In the convention $(p,q)=(\text{D5},\text{NS5})$, the $S$ transformation sends $(p,q)$ to $(-q,p)$. In particular, each compact D5 edge becomes an NS5 edge of the same multiplicity, and T-dualizing back along $y$ exchanges the reduction from $\chi$ to $\theta$, up to orientation. The compact edges now mark degeneration of the surviving geometric circle, while the original pure NS5 legs supply D6 sources in the exchanged reduction. A quick way to identify these sources is to use the collapsing primitive cycle
\[
 \gamma=p\chi-q\theta
\]
on the original torus in the conventions of \cref{tab:conifoldweb}. Reducing on $\theta$ gives a continuous fixed locus along a leg precisely when $p=0$. For a primitive leg with $p\ne0$, the $\theta$ action on the surviving circle has stabilizer of order $|p|$, since its degree in $T^2/\langle\gamma\rangle$ is $|\det(\theta,\gamma)|$. Thus $|p|=1$ gives a free action along the open leg, while $|p|>1$ requires accounting for a finite quotient. This test applies on open edges; at vertices and for nonprimitive stacks one needs the toric local model.

Let us now see what the exchanged D6 looks like locally. At a smooth unit-charge fixed curve with normal $\theta$ weights $(1,-1)$, let $a,b$ be the two normal complex coordinates upstairs. The invariant $f=ab$ is then a local defining function of the exchanged D6 in the complex quotient, and the mobile D2 has the local vectorlike pair with coupling $W=fQ\tQ$ and a factor $f$ in $V_+V_-$ in the abelian level-zero patch~\cite{BCC1,GukovTong}. For a single conifold edge the two pure NS5 legs give the two factors $X$ and $Y$ of \cref{sec:benchmarkmirror}. They are the two local flavor divisors of frame (b), while the original compact D6 becomes the intervening geometric degeneration.

\subsection{An \texorpdfstring{$A_2$}{A2} example}
As an illustration we choose incoming slopes $s^-=(1,0,0)$ in the fixed $(\theta,\chi)$ basis, take $t_1,t_2>0$ in the neighborhood used for the web, and read the centers from left to right as $0,1,2$. \Cref{tab:A2} lists two charge patterns.
\begin{table}[htbp]
\centering\small
\begin{tabular}{@{}llll@{}}
\toprule
$(N_1,N_2)$ & $\Delta(t_1',t_2')$ & $s^+$ & $p=0$ legs before $S$ \\
\midrule
$(1,0)$ & $(2,-1)$ & $(0,1,0)$ & $j=1,2$ below, $j=0,2$ above \\
$(1,1)$ & $(1,1)$ & $(0,0,1)$ & $j=1,2$ below, $j=0,1$ above \\
\bottomrule
\end{tabular}
\caption{Two compact charge patterns on an $A_2$ surface with incoming slopes $s^-=(1,0,0)$: slope jumps, outgoing slopes, and the legs with $p=0$ that supply D6 sources after the exchange.}
\label{tab:A2}
\end{table}
In the first case the compact degeneration in the exchanged frame lies over $[z_0,z_1]$, while in the second it lies over both $[z_0,z_1]$ and $[z_1,z_2]$. At the middle center the two compact charges cancel in \eqref{eq:mirror-web-jump}, so the leg there keeps its slope. Note that the table lists open fixed legs; in order to glue them across a vertex, one must use the local toric quotient. These examples therefore specify the local exchanged geometry and the loci that can supply probe matter, whereas a global probe superpotential also requires the vertex data and the chosen completion of the web.

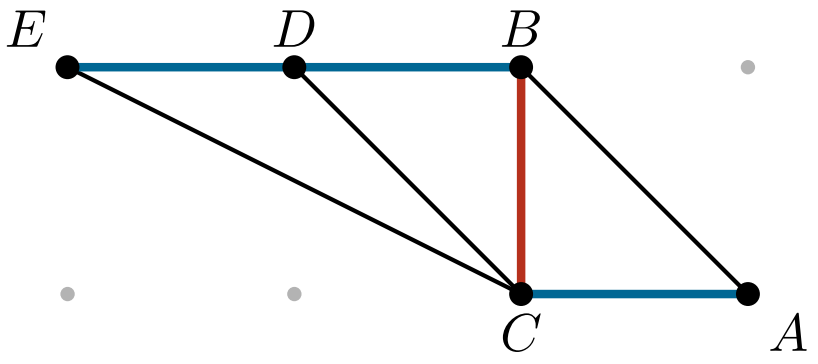
\begin{figure}[htbp]
\centering
\begin{tikzpicture}[scale=1.5,font=\small]
\foreach \x in {-3,...,0} \foreach \y in {0,1} \fill[gray!60] (\x,\y) circle (0.9pt);
\coordinate (A) at (0,0);  \coordinate (B) at (-1,1); \coordinate (C) at (-1,0);
\coordinate (D) at (-2,1); \coordinate (E) at (-3,1);
\draw[thick] (A) -- (B) -- (D) -- (E) -- (C) -- cycle;
\draw[thick] (C) -- (D);
\draw[line width=1.6pt,BrickRed] (B) -- (C);
\draw[line width=1.6pt,MidnightBlue] (A) -- (C);
\draw[line width=1.6pt,MidnightBlue] (B) -- (D);
\draw[line width=1.6pt,MidnightBlue] (D) -- (E);
\foreach \p/\pos in {A/below right,B/above,C/below,D/above,E/above left}
  \fill (\p) circle (1.5pt) node[\pos] {$\p$};
\end{tikzpicture}
\caption{The toric completion used for $(N_1,N_2)=(1,0)$, with height-one rays $A,\dots,E$ and cones $ABC$, $BCD$, $CDE$. The red edge $BC$ is the original $\chi$-fixed curve that carries the wrapped D6. The blue edges $AC$, $BD$, $DE$ have ray difference $-\theta$; they are the $\theta$-fixed lines that supply D6 sources after the exchange.}
\label{fig:A2toric}
\end{figure}

\paragraph{Toric gluing for \texorpdfstring{$(N_1,N_2)=(1,0)$}{(N1,N2)=(1,0)}.}
We now glue the toric charts of a completion directly, keeping the exchanged circle $\theta$ fixed throughout; this is the toric case of the patchwise approach of~\cite[\S7]{CollinucciWebs}. Write $z=\mu_\theta$ and $r=\mu_\chi$, and place the three centers at $0,L,L+M$ on the wall $r=0$, with $L,M>0$. We choose the height-one rays over
\[
 A=(0,0),\quad B=(-1,1),\quad C=(-1,0),\quad
 D=(-2,1),\quad E=(-3,1)
\]
and the unimodular maximal cones $ABC$, $BCD$, $CDE$ (\cref{fig:A2toric}). The moment polyhedron $h\ge \max\{0,z-r,z,2z-r-L,3z-r-2L-M\}$, with $h$ the third moment coordinate, gives the leg positions $(z_0,z_1,z_2)=(r,L,L+M)$ just below $r=0$ and $(0,L+r,L+M)$ for $0<r<M$, and the original $\chi$-fixed edge $BC$ lies over $r=0$, $0\le z\le L$.

In the lifted lattice $\theta=(1,0,0)$, and the edges $AC$, $BD$ and $DE$ have primitive ray difference $-\theta$. They correspond respectively to the $j=0$ leg above the wall, the $j=1$ leg below it, and the spectator $j=2$ leg that continues across the wall. The chart functions and the images of the fixed lines under $(X,Y,z)$ are
\[
\begin{array}{cccc}
 \toprule
 \text{cone} & \text{coordinates} & (X,Y,U,V) & \text{fixed-line image}\\ \midrule
 ABC &(a,b,c)&(ac,b,ab^2,c)&X=0,\ z=0\\
 BCD &(d,e,f)&(e,df,d^2f,ef)&Y=0,\ z=L\\
 CDE &(g,h_3,i)&(g,h_3i,h_3,gh_3i^2)&Y=0,\ z=L+M .\\
 \bottomrule
\end{array}
\]
The $\theta$ weights are $(1,0,-1)$ in the first two charts and $(0,1,-1)$ in the third, so each fixed line has normal weights $(1,-1)$, and the two lines over $Y=0$ are separated by $M$.

The completion has a definite range in $r$: above the wall $t_2=M-r$, so $C_2$ shrinks at $r=M$ in every completion with these slopes, and beyond the third vertex, at $(z,r)=(L+M,M)$, the legs $j=1,2$ merge into the edge $CE$, along which $\chi$ has a $\Z_2$ stabilizer. The smooth $A_2$ fibration therefore holds for $r<M$, which contains the wall. The dual-cone semigroup is generated by the characters of $(X,Y,U,V)$, with exponents $(0,-1,1)$, $(0,1,0)$, $(1,2,1)$ and $(-1,-1,0)$, subject to the single relation
\begin{equation}\label{eq:a2mirrorSPP}
 UV=XY^2 .
\end{equation}
The affinization is thus the suspended pinch point. On the two charts adjacent to the wrapped edge, the functions $(U',V')=(ab,c)$ and $(d,ef)$ give $U'V'=XY$, so the extra factor of $Y$ in \eqref{eq:a2mirrorSPP} comes from the spectator edge of the completion.

\paragraph{Both quotients.} The two reductions can now be read off from \eqref{eq:a2mirrorSPP}. The $\theta$ weights of $(X,Y,U,V)$ are $(0,0,1,-1)$, so the $\theta$-invariants are generated by $X$, $Y$ and $UV=XY^2$, and the base of frame (b) is $\C^2_{X,Y}$, with D6 sources on $X=0$ and, twice, on $Y=0$. The $\chi$ weights are $(-1,1,2,-1)$, and the $\chi$-invariants are generated by
\[
 \mathsf a=YV,\qquad \mathsf b=X^2U,\qquad \mathsf c=XY,\qquad \mathsf a\mathsf b=\mathsf c^3 ,
\]
where the relation follows from \eqref{eq:a2mirrorSPP}. This is the $A_2$ surface of frame (a), as required. In the coordinates $(m_1,m_3)$ of the character lattice, the $\chi$-invariant characters form the cone generated by $(-1,0)$ and $(1,3)$, whose Hilbert basis $(-1,0),(0,1),(1,3)$ gives $\mathsf a,\mathsf c,\mathsf b$.

For split, fluxless flavor data, this geometry suggests a level-zero abelian mobile probe with three vectorlike pairs,
\[
 W=XP_0Q_0+Y(P_1Q_1+P_2Q_2),\qquad V_+V_-=XY^2.
\]
In a common real-mass convention the three pairs become massless at $\sigma=0,L,L+M$, up to an overall shift. The monopole relation records the holomorphic mass determinant, while the marked circle and its moment map recover the relative real masses. Assigning these flavor modes to the fractional sectors, however, requires the junction data, which we leave open (\cref{sec:open}). On the other side of the exchange, the framed quiver of \cref{sec:framedAn} for a D6 on $C_1$, with the proposed monopole superpotential \eqref{eq:WframedA2mon}, has \eqref{eq:a2mirrorSPP} as its chiral ring and the same sphere partition function as this probe, so that the two form a candidate mirror pair; without that term, neither statement holds.

\subsection{A D7 deformation of the double flavor leg}
The double flavor leg on $Y=0$ admits a deformation, which we now describe. On the open set $X\ne0$ of \eqref{eq:a2mirrorSPP}, put $u=U/X$ and $v=V$. The affine equation becomes $uv=Y^2$ over the longitudinal coordinate $X\in\C^*$, which is the transverse $A_1$ singularity associated to the two parallel flavor legs $BD$ and $DE$. After $S$ both are D5 legs, and we consider their termination on a common D7 in that frame. We use the recombination rule of~\cite[\S5.4]{CollinucciWebs}, whose uplift is $uv=\det T$. Its block of size two has the transverse coordinate on the diagonal, $-1$ above it, and $-w_+q\tq$ in the corner, where $w_+$ is the $\C^*$ coordinate along the legs and $q\tq$ is the meson of that reference. Taking $w_+=X$ on this patch and setting the meson to a constant $\lambda$, we obtain the local tachyon and its uplift
\begin{equation}\label{eq:a2d7local}
 T_{[2]}=\begin{pmatrix}Y&-1\\ -\lambda X&Y\end{pmatrix},
 \qquad uv=\det T_{[2]}=Y^2-\lambda X .
\end{equation}
For $\lambda\ne0$, the projected D6 curve $Y^2=\lambda X$ is connected and its two sheets exchange around $X=0$, while setting $\lambda=0$ recovers the affine equation on this patch. Note, however, that the matrix at $\lambda=0$ still has the upper off-diagonal entry, so its cokernel differs from that of the split matrix $\operatorname{diag}(Y,Y)$.

A polynomial extension of \eqref{eq:a2d7local} that retains the $X=0$ flavor factor is
\begin{equation}\label{eq:a2d7global}
 UV=X(Y^2-\lambda X).
\end{equation}
The original $\theta$ action on $(U,V)$ with weights $(1,-1)$ survives. On the other hand, the $\chi$ weights on $(X,Y,U,V)$ are $(-1,1,2,-1)$, so $UV$ and $XY^2$ both have $\chi$ weight $1$, while $X^2$ has weight $-2$. At fixed $\lambda\ne0$ the original $\chi$ action is therefore broken.

For $\lambda\ne0$, \eqref{eq:a2d7global} has an isolated singularity at the origin, and blowing up the ideal $(U,X)$ gives a small resolution. The charts $U=Xp$ and $X=Uq$ have equations
\[
 pV=Y^2-\lambda X,\qquad V=q(Y^2-\lambda Uq),
\]
respectively. Both are smooth, and the fiber over the origin is a single $\PP^1$, with $pq=1$ on the overlap. With $Z=\lambda X-Y^2/2$ the equation becomes $4\lambda UV=(Y^2+2Z)(Y^2-2Z)$, Reid's pagoda of width two~\cite{Reid}, whose exceptional curve has normal bundle $\cO\oplus\cO(-2)$.

In the resolution the $\theta$-fixed locus has two components, $\{U=q=0\}$, which is the $X=0$ flavor, and $\{p=V=0,\ Y^2=\lambda X\}$, and the exceptional $\PP^1$ joins them. Since it is $\theta$-invariant, with fixed points at $p=0$ and $q=0$, the real masses of the two components differ by its area. The connected fixed curve over $Y^2=\lambda X$ has constant $\mu_\theta$ for an invariant K\"ahler form, so the recombined branch has a single real mass for this component. In particular, the split real separation $M$ between the two original $Y=0$ components cannot be held fixed at a nonzero value in a continuous equivariant recombination of those components.

We stress that the local rule determines \eqref{eq:a2d7local} on $X\ne0$, while \eqref{eq:a2d7global} is a choice of extension. Ref.~\cite{CollinucciWebs} applies the local rule patchwise and superposes per-leg deformations into a single hypersurface (\S7.2 there), with global consistency left as a gluing check. For one leg of $\C^3$ the deformation is absorbed by a coordinate shift and does not affect the other legs (\S7.2.1 there). Deriving \eqref{eq:a2d7global} from a completed IIB web requires that gluing check, the D7 monodromy cut, and the endpoint data at the neighboring mixed leg.

\subsection{Fractional probes}
So far we have discussed the mobile probe. The same $S$ transformation also tracks the five-brane boundary charges of each fractional D3 segment. For the aligned $A_1$ example the resulting interval, with a Dirichlet end on a pure D5 and a second end on a mixed leg, is discussed in \cref{sec:obstruction}; in particular, the compact edge supplies no ordinary transverse D5 framing of this interval. The geometric construction applies to the mobile probe, and \cref{sec:mirror} tests the one-edge case by a protected observable, as \cref{sec:framedAn} does for the $A_2$ example. Determining how the degree-zero map $\varepsilon$ and the fractional magnetic sectors appear after $S$, however, requires the full junction theory. For $D$- and $E$-type surfaces the slope-jump dictionary still applies in its stated domain, while the web construction here uses the triholomorphic circle of the $A$-series.

\section{The framed quiver for many D6-branes}
\label{sec:SUNk}
\subsection{The \texorpdfstring{$SU(N)_k$}{SU(N)k} family}
\label{sec:SUNkgeom}
We now put $N$ coincident D6-branes on $C$, and ask how much of the framed construction survives. The toric diagram of the family has a vertical column $x_1,\dots,x_{N+1}$ ($x_i$ at height $N+1-i$) and lateral points $x_l=(-1,N+1-k_l)$, $x_r=(1,N+1-k_r)$ with $1\le k_l,k_r\le N+1$. The vertical projection is $z_1=x_l$, $e=\prod_ix_i$, $z_2=x_r$, on which the relative $U(1)$ acts with charges $(1,-2,1)$. The D6 locus is $e^N=0$, i.e.\ $N$ D6-branes on $C$, and the 5d level is $k_5=N+2-k_l-k_r$. Examples include:
\begin{itemize}
\item $N=1$, $(k_l,k_r)=(1,2)$: the conifold;
\item $N=2$, $k_l=k_r=2$: local $\mathbb F_0$, $k_5=0$;
\item $N=2$, $(k_l,k_r)=(2,1)$: local $\mathrm{dP}_1$, $k_5=1$.
\end{itemize}
With the curve classes of the column at zero size, the D-terms give
\begin{equation}\label{eq:tSUNk}
t_C(r)=\begin{cases}\zeta_s+(k_l+k_r-2)\,r, & r>0,\\ \zeta_s+(2N+2-k_l-k_r)\,|r|, & r<0.\end{cases}
\end{equation}
The jump is $2N=-C\cdot\Sigma$, and the average slope, in the orientation in which $U(1)_M$ gives $x_{N+1}$ charge $+1$, is $-k_5$.

\subsection{\texorpdfstring{$N$}{N} D6-branes}
\label{sec:framedN}
The framed construction generalizes with $\cW=\mathcal V_1\oplus\C^N_F$ and gauge group $U(1)_0\times U(N+1)$:
\begin{itemize}
\item the framing is $\psi\in\Hom(\C^N_F,\cW)$, i.e.\ $N$ fundamentals;
\item $A_i\in\Hom(\mathcal V_0,\cW)$;
\item $\Xi\in\Lambda^N\cW\otimes\det_F^{-1}$;
\item $T_i\in\Hom(\Lambda^{N+1}\cW,\mathcal V_0)\otimes\det_F$;
\end{itemize}
with
\begin{equation}\label{eq:WframedN}
W=(\Xi\wedge A_1)\,T_1-(\Xi\wedge A_2)\,T_2 .
\end{equation}
The $N+1$ components of $\Xi$ are labeled by the omitted slot: omitting the node-1 slot gives $\phi$, while omitting D6 slot $g$ gives $P_g$. In the gauge $\psi=(0;\mathbf 1_N)$, \eqref{eq:WframedN} is the fractional superpotential with $N$ flavor pairs, up to signs of fields, and the stabilizer of an injective $\psi$ is $\C^*\ltimes\C^N$, acting as the $N$ classes $\varepsilon_g$. We have checked this symbolically for $N\le3$. Note that full rank of the framing is a condition on this presentation; as we will see, the vacuum analysis in \cref{sec:vacua} exhibits where it fails.

Each Cartan generator of $U(N+1)$ has $2N+4$ odd-charge fields, and each off-diagonal pair $w_rw_s$ gets $N+1$ contributions ($N-1$ from $\Xi$, two from $T$). With
\[k_{00}=k_0,\qquad k_{0r}=m,\qquad k_{rs}=\kappa\,\delta_{rs}+\lambda ,\]
\eqref{eq:parity} therefore requires $k_0,m\in\Z$, $\kappa+\lambda\in\Z$ and $\lambda\in\Z+\tfrac{N+1}2$. The slope and the absence of Romans mass fix
\begin{equation}\label{eq:framedlevels}
m+\kappa+\lambda=k,\qquad k_0+2m+\kappa+\lambda=0 .
\end{equation}
In particular, for even $N$ the $SU(N+1)$ level is half-integral.
\subsection{Mobile slopes and monopoles}
On the mobile slice for $N$ coincident D6-branes, the bare relative FI shift is $kr$ by \eqref{eq:framedlevels}. The $N$ components $P_g$ and the $N$ framing components in the node-1 slot each contribute $\tfrac12|r|$, while opposite diagonal charges cancel in the diagonal level shift. Thus
\begin{equation}\label{eq:tCstack}
 t_C(r)=\zeta_\cW+kr+N|r|.
\end{equation}
For flux $(1;1,0,\dots,0)$ the bare charges after freezing the D6 slots are
\begin{equation}\label{eq:qV}
 q_s(V_\pm)=\mp k-N,\qquad q_D(V_\pm)=0.
\end{equation}
Since the abelian GLSM has $N$ pairs with complex mass $e$, we also have
\begin{equation}\label{eq:VVE}
 V_+V_-=e^N.
\end{equation}

\subsection{Levels on the fractional Coulomb branch}
\label{sec:pernodeframed}
Let us now turn to the fractional Coulomb branch. There the constituents $\hS_0$ (node~0) and $\hS_1$ (node~1), at positions $\sigma_0$ and $\sigma_1$, carry the effective levels \eqref{eq:pernode}, with $n(r)=k+N\sgn r$. These follow from the D4 Wess--Zumino term, from the M5-brane on the lens space $L_r$, and from the charges of the IIB legs (\cref{sec:lens}). As it turns out, the framed theory reproduces them under one condition on its levels.

Take $\sigma=(\sigma_0;\sigma_1,0,\dots,0)$ with $\sigma_0\neq\sigma_1$ and the D6 slots frozen. The framed theory of \cref{sec:framedN} then has
\begin{equation}\label{eq:framedpernode}
k_{00}^{\mathrm{eff}}=k_0-N\sgn\sigma_0,\qquad k_{11}^{\mathrm{eff}}=\kappa+\lambda+N\sgn\sigma_1,\qquad k_{01}^{\mathrm{eff}}=m ,
\end{equation}
and it reproduces \eqref{eq:pernode} if and only if $(k_0,m,\kappa+\lambda)=(-k,0,k)$. To see this, note that the massive fields charged under $(c_0,w_1)$ fall into four groups:
\begin{itemize}
\item the node-1 components of $A_i$, of charge $(-1;1)$ and mass $\sigma_1-\sigma_0$;
\item $T_i$, of charge $(1;-1)$ and mass $\sigma_0-\sigma_1$;
\item the $2N$ D6-slot components of $A_i$, of charge $(-1;0)$ and mass $-\sigma_0$;
\item the $N$ components $P_g$ of $\Xi$ and the $N$ node-1 components of $\psi$, of charge $(0;1)$ and mass $\sigma_1$.
\end{itemize}
The $W$-bosons cancel, the first two groups cancel each other in all three entries, and the last two give the stated shifts. Comparing with \eqref{eq:pernode} for both signs of $\sigma_0$ and $\sigma_1$ gives the three conditions. We have also checked this with the ancillary script \texttt{mirror-web-check.py} for $N\le4$.

\paragraph{Consequences.} Let us list a few consequences of this result.
\begin{itemize}
\item The conditions are compatible with \eqref{eq:framedlevels}. In fact, since \eqref{eq:framedlevels} gives $k_0=-k-m$ and $\kappa+\lambda=k-m$, the three conditions reduce to the single condition $m=0$.
\item A semiclassical scan of the one-loop vacuum equations admits, for the conifold, the zero-level choice and $\pm(1,-1,1,0)$; the conditions exclude the latter, which have $m=\mp1$. For $N=2$ and $k=1$ the scan admits $(-1,0,\tfrac32,-\tfrac12)$, $(-1,0,\tfrac12,\tfrac12)$ and $(0,-1,\tfrac32,\tfrac12)$. The two $m=0$ choices both pass; they share $\kappa+\lambda=1$ and differ only in how it splits between $\kappa$ and $\lambda$, while $(0,-1,\tfrac32,\tfrac12)$ is excluded.
\item Since only the node-1 slot is probed, $\lambda$, which splits the $U(N+1)$ level between its $SU(N+1)$ and $U(1)$ parts, is not fixed.
\item The asymmetric quiver has $k_{11}^{\mathrm{eff}}=k_1+\frac N2\sgn\sigma_1$, so node~1 jumps by half the geometric value; the missing half is $\psi_{\mathrm{top}}$, as in \cref{sec:framedoneloop}.
\end{itemize}

\subsection{Partial blowdown and the average flux}
\paragraph{$SU(N)_k$.} We can now compare the framed data with the toric geometry. In the toric coordinates of \cref{sec:SUNkgeom}, set
\begin{equation}\label{eq:isoSUNk}
z_1=x_l,\quad z_2=x_r,\quad e=\prod_{i=1}^{N+1}x_i,\quad V_+=\prod_ix_i^{\,i-1},\quad V_-=\prod_ix_i^{\,N+1-i}.
\end{equation}
\begin{enumerate}
\item $V_+V_-=e^N$ holds identically.
\item The relative $U(1)$ of $Y$ acts on $V_\pm$ with charges $(2-k_l-k_r,\ k_l+k_r-2N-2)$, which equal \eqref{eq:qV} if and only if $k=-k_5$. Independently, the geometric average slope of \eqref{eq:tSUNk} is $-k_5$, so the two determinations agree with $\sigma=r$.
\item The column curve classes, which collapse in the IIA limit, act trivially, since their charge rows $(1,-2,1)$ annihilate the exponents in \eqref{eq:isoSUNk}.
\end{enumerate}
\begin{table}[htbp]
\centering\small
\begin{tabular}{lcccc}
\toprule
geometry & $N$ & $k=-k_5$ & $q_s(V_+),q_s(V_-)$ & example framed levels $(k_0,m,\kappa,\lambda)$\\\midrule
conifold & 1 & 0 & $-1,-1$ & $(0,0,0,0)$\\
local $\mathbb F_0$ & 2 & 0 & $-2,-2$ & $(0,0,\mp\tfrac12,\pm\tfrac12)$\\
local $\mathrm{dP}_1$ & 2 & $-1$ & $-1,-3$ & $(1,0,-\tfrac32,\tfrac12)$\\
\bottomrule
\end{tabular}
\caption{Examples of the $SU(N)_k$ dictionary: the average flux $k$, the relative monopole charges and a choice of framed levels compatible with \eqref{eq:framedlevels} and \cref{sec:pernodeframed}.}
\label{tab:SUNk}
\end{table}
In \cref{tab:SUNk}, the $\mathrm{dP}_1$ row is the parity image of the $k=+1$ choice $(-1,0,\tfrac32,-\tfrac12)$. Local $\mathbb F_0$ and local $\mathrm{dP}_1$ have identical D6 data, the same superpotential and the same relation $V_+V_-=e^2$; they differ only in the levels, i.e.\ in the average slope of \eqref{eq:tSUNk} and in how $e^2$ splits between $V_+$ and $V_-$. The Chern--Simons levels therefore carry geometric information that the D6 data do not. Whether the framed theory gives the full quantum ring away from the mobile branch remains open.

The toric map itself factors through the partial blowdown, as we now explain. The $N-1$ column curve parameters are set to zero in the coincident-D6 limit, and quotienting their coordinates at zero FI amounts to taking invariants under the torus with consecutive weight rows $(1,-2,1)$. An invariant monomial in the $x_i$ has exponents $a_i\ge0$ satisfying $a_j-2a_{j+1}+a_{j+2}=0$, so the exponents form an integral arithmetic progression. For nonnegative common difference $d$ the monomial is $e^{a_1}V_+^d$, and for negative difference it is $e^{a_{N+1}}V_-^{-d}$. The only relation is \eqref{eq:VVE}, which reduces any monomial to one of these forms, while the lateral coordinates are unaffected by the column torus. The subsequent relative quotient uses the weights in \eqref{eq:qV} and the FI chamber of the reduced surface. This recovers the partial-blowdown dictionary of the earlier, unpublished \emph{Threefolds from 3d} program with A.~Collinucci at the level of the mobile toric quotient.

\subsection{Additional classical vacua for coincident stacks}
\label{sec:vacua}
Unlike the single D6, the coincident-stack theory has additional classical solutions at $\sigma=0$. In this subsection we exhibit them directly, both in the abelian GLSM and from the framed moment maps, and at the end we compare them with a semiclassical scan.

\paragraph{Abelian GLSM.} In the abelian GLSM with $a=1$ and all chirals zero,
\begin{align*}
\zeta_D^{\mathrm{eff}}&=k\,\sigma_s+\tfrac N2\big(|\sigma_s+\sigma_D|-|\sigma_s-\sigma_D|\big),\\
\zeta_s^{\mathrm{eff}}&=\zeta_s+k\,\sigma_D+k_{ss}\sigma_s-|\sigma_s|+\tfrac N2\big(|\sigma_s+\sigma_D|+|\sigma_s-\sigma_D|\big).
\end{align*}
For the conifold the first equation forces $\sigma_s\sigma_D=0$. On $\sigma_s=0$ the second reads $\zeta_s+|\sigma_D|=0$, which has no solution for $\zeta_s>0$. On $\sigma_D=0$ it reads $\zeta_s+k_{ss}\sigma_s=0$, which gives an isolated all-zero matter candidate for $k_{ss}\neq0$ and none for $k_{ss}=0$.

For $N\ge2$ the situation is different. At $e=\sigma_D=\sigma_s=0$ take $P_1=Q_2=p\ne0$ and set the other flavors to zero. Then the F-term $\sum_f P_fQ_f=0$ and the diagonal D-term both hold, while the relative D-term fixes $|z_1|^2+|z_2|^2=\zeta_s-2|p|^2$, which can be positive. The meson $P_1Q_2$ has relative charge two, so on a patch $z_i\ne0$ the gauge-invariant ratio $P_1Q_2/z_i^2$ distinguishes these vacua from the pointlike mobile probe. D2 charge dissolved in the coincident D6 stack is a possible interpretation of this flavor-condensation locus.

\paragraph{The framed stack at $\sigma=0$.} Let us now find the corresponding vacua of the framed theory. Write $\zeta=\zeta_\cW=-\zeta_0>0$, $c=\|\Xi\|^2$, and $B=\sum_i A_iA_i^\dagger$, and recall that $\Xi\in\Lambda^N\cW$. When $c>0$, let $H=\ker(\Xi\wedge-)\subset\cW$. The F-terms force $T_i=0$ and $A_i\in H$, and the $U(1)_0$ moment map gives $\operatorname{tr} B=\zeta$. As $\Xi$ spans $\Lambda^NH$, its $U(N+1)$ moment map is $c\Pi_H$, with $\Pi_H$ the orthogonal projector onto $H$. Hence
\begin{equation}\label{eq:stackmoment}
 \psi\psi^\dagger=\zeta\mathbf 1_{\cW}-B-c\Pi_H .
\end{equation}
The right-hand side equals $\zeta$ on $H^\perp$. Its restriction to $H$ is positive semidefinite and has a zero eigenvalue because $\psi$ has $N$ columns, so the largest eigenvalue of $B$ is $\zeta-c$. Since the rank of $B$ is at most two and its trace is $\zeta$, the second eigenvalue is $c$. For $N=1$ this is impossible, whereas for every $N\ge2$ it gives the following locus:
\[
\begin{array}{ccc}
\toprule
\text{range} & \text{nonzero eigenvalues of }B & \operatorname{rank}\psi\\\midrule
0<c<\zeta/2 & \zeta-c,\ c & N\\
c=\zeta/2 & \zeta/2,\ \zeta/2 & N-1 .\\
\bottomrule
\end{array}
\]
Conversely, choose $A_1,A_2$ along two orthogonal vectors in $H$ with squared norms $\zeta-c,c$. The right-hand side of \eqref{eq:stackmoment} then factors as $\psi\psi^\dagger$ with $N$ columns, which constructs vacua throughout the displayed range. In particular for $N=2$ and $c=\zeta/2$, an orthonormal basis $\mathbf e_0,\mathbf e_1,\mathbf e_2$ gives the solution
\[
 A_1=\sqrt{\zeta/2}\,\mathbf e_1,\quad A_2=\sqrt{\zeta/2}\,\mathbf e_2,\quad
 \Xi=\sqrt{\zeta/2}\,\mathbf e_1\wedge\mathbf e_2,\quad \psi=(\sqrt{\zeta}\,\mathbf e_0,\ 0).
\]
At $\sigma=0$ the Chern--Simons terms in the moment maps vanish, so this family exists at every level in \eqref{eq:framedlevels} at zero background mass.

\paragraph{Comparison of the two loci.} The framed $\Xi\ne0$ locus and the flavor-condensation locus of the abelian GLSM have the same holomorphic dimension. Identifying $\Lambda^N\cW\cong\cW^\vee\otimes\det\cW$, $\Xi$ becomes a linear form $\ell$ on $\cW$ with $\Xi\wedge A_i=\ell(A_i)$, and the $\Xi\ne0$ component of the F-term variety, $\{\ell\ne0,\ T=0,\ \ell(A_1)=\ell(A_2)=0\}$, has dimension $(N+1)+2N+N(N+1)$. The complexified gauge group, of dimension $(N+1)^2+1$, acts with trivial stabilizer at the solutions with $0<c<\zeta/2$, so the quotient has dimension $2N-1$. In the abelian GLSM, $\{e=0,\ \sum_fP_fQ_f=0\}$ has dimension $2+2N-1$, and dividing by $U(1)_D\times U(1)_s$ again leaves $2N-1$. The boundaries match as well: in the abelian GLSM the D-terms give $|P|=|Q|$ and $|z_1|^2+|z_2|^2=\zeta_s-2|P|^2$, so that $z=0$ at $|P|^2=\zeta_s/2$; in the framed theory the conifold coordinates are the minors $\psi_1\wedge\dots\wedge\psi_N\wedge A_i$, which vanish exactly at the rank-deficient endpoint $c=\zeta/2$. Both endpoint strata have expected dimension $2N-3$, which suggests the identification $c\leftrightarrow|P|^2$; an explicit map between the loci remains open.

\paragraph{Semiclassical scan.} A scan of the one-loop vacuum equations, face by face on the Cartan torus and for finite ranges of levels, finds no off-branch candidates for the conifold at zero levels; two more level choices pass after a pure Chern--Simons refinement, and both are excluded by the condition on the fractional levels in \cref{sec:pernodeframed}. For a stack, the numerical filter of such a scan does not distinguish the $\Xi=0$ mobile locus from the full-rank $\Xi\ne0$ vacua above, so the exact family replaces its classification of vacua at $\sigma=0$.
\section{Outlook}
\label{sec:outlook}

We conclude with a few further directions suggested by the construction, and a list of open problems.

\subsection{Beyond toric geometry}
\label{sec:nontoric}
A D6 stack on a holomorphic locus enters the probe as $W_{\mathrm{fl}}=\tQ\,\mathcal M(Z)\,Q$, whose light modes are fixed by the kernel and cokernel of $\mathcal M$ rather than by $\det\mathcal M$, as in the T-brane phenomenon~\cite{Tbrane,CGSV}. When the D6 locus is not the zero set of a function, as in this paper, $\mathcal M$ is a section of a nontrivial bundle, and the degree-zero class is how this shows up in the open-string complex. The earlier \emph{Threefolds from 3d} program also proposed non-toric $D_4$ conformal-matter geometries, with $P_{D_4}(x,y,z)=0$ and $V_+V_-=Q(x,y,z)$; their flavor mass determinant and the additional monopole generators at the non-abelian nodes still require a calculation.
\subsection{Open problems}
\label{sec:open}
\begin{enumerate}
\item \emph{$n$ D2-branes.} For rank $n$ at both nodes, $T$ must become an $n\times n$ map out of $\cW$, and $\det^{-1}$ has no obvious analog. Such a generalization is needed for $\operatorname{Sym}^n$ of the fourfold and for comparison with frame (b) at rank $n$~\cite{BCC1,BCC2}.
\item \emph{Interior curves and the monopole superpotential.} For $A_2$ the proposed monopole superpotential \eqref{eq:WframedA2mon}, and for any end curve the analogous coupling, reproduce the chiral ring of the exchanged geometry, and for $A_2$ also the sphere partition function of the probe of \cref{sec:ademirror}. For an interior curve of $A_n$, $n\ge3$, the geometry requires the mesons on the two sides of node~0 to differ, as $X$ and $Y$, while keeping their masses independent; the couplings we have tried do not achieve this. Since the theory without monopole term misses one toric generator for an end curve and two for an interior curve, we expect the obstruction to be of the s-rule type of~\cite{CollinucciWebs}; making this precise requires realizing the compact edge with seven-branes, whose tachyon data~\cite{CollinucciWebs} should then translate into monopole superpotentials as in~\cite{CMV}. It would be important to find the correct coupling for interior curves, to derive the monopole superpotential from first principles, as for the monopole terms of~\cite{CMV}, to replace the classical vacuum analysis of \cref{sec:framedAn} by a quantum analysis of the geometric branch, to interpret the action of $U(1)_M$ on $\Delta$, $a_2$ and $b_2$, and to extend the construction to stacks and to D6-branes on several curves.
\item \emph{D6 stacks.} Matching the fractional levels leaves $\lambda$ unfixed (\cref{sec:pernodeframed}). The $\Xi\ne0$ locus of the framed theory and the flavor-condensation locus of the abelian GLSM have the same dimension $2N-1$ and matching endpoint strata (\cref{sec:vacua}). It would be desirable to construct the map between them, and to identify both loci, including the rank-deficient endpoint, in the brane description.
\item \emph{Origin of the framing.} We would like a derivation of $L_F$ and $\psi$ from the open-string BV action, presumably through the cones \eqref{eq:cone} and \eqref{eq:coneP}.
\item \emph{Further protected observables.} The sphere comparison in \cref{sec:mirror} gives a map of continuous backgrounds, and a comparison of the twisted index would further test the mirror map, including the magnetic sectors and the choice of global gauge group.
\item \emph{Other circle reductions.} The local $\mathbb F_0$ web has a quarter-turn symmetry, which exchanges its vertical and horizontal reductions and suggests an infrared self-duality of the mobile descriptions; how the additional stack vacua behave under this exchange remains open. The horizontal reduction of local $\mathrm{dP}_1$, on the other hand, gives one D6 on a compact curve and one on a non-compact curve.
\item \emph{Mathematical comparison.} It remains to be seen whether the framed quivers of~\cite{ButsonRapcak} cover divisors containing $C$, and how they treat the degree-zero class.
\item \emph{Mirrors beyond the conifold.} The geometric circle exchange of \cref{sec:ademirror} leaves the fractional junction theory to be determined. Beyond the $A_2$ pair of \cref{sec:framedAn} and the interior curves of item~2, it would be very interesting to find mirror descriptions of other framed quivers, for example for coincident D6 stacks.
\end{enumerate}
\appendix
\crefalias{section}{appendix}\crefalias{subsection}{subappendix}

\section{Ext computations}
\label{app:ext}

In this appendix we collect the Ext groups used in \cref{sec:complex,sec:mechanism}, and show that the degree-zero class cannot be removed by a twist or a shift of the D6.

\subsection{Formulas}
For $Y=\Tot\cO_{\PP^1}(-2)$ with zero section $i:C\hookrightarrow Y$, and line bundles $L,M$ on $C$, we have
\begin{equation}
\Ext^j_Y(i_*L,i_*M)=H^j(C,L^\vee M)\oplus H^{j-1}(C,L^\vee M\otimes\cO_C(-2)),
\end{equation}
since the normal bundle is $\cO(-2)$ and the local-to-global spectral sequence degenerates for the total space of a line bundle. On $\C_w$ we will use
\[
\Ext^\bullet(\cO_0,\cO_{\C})=\C[-1],\qquad\Ext^\bullet(\cO_\C,\cO_0)=\C,\qquad \Ext^\bullet(\cO_0,\cO_0)=\C\oplus\C[-1].
\]
For $\hS=S\boxtimes\cO_0$ and $\Ds=\mathcal E\boxtimes\cO_{\C}[n]$, the K\"unneth formula then gives
\[
\Ext^j(\hS,\Ds)=\Ext^{j+n-1}_Y(S,\mathcal E),\qquad \Ext^j(\Ds,\hS)=\Ext^{j-n}_Y(\mathcal E,S).
\]

\subsection{All twists of the D6}
Let us take $\Ds_m=i_*\cO_C(m)\boxtimes\cO_{\C_w}[1]$. The mixed Ext groups for each twist are listed in \cref{tab:twists}.
\begin{table}[htbp]
\centering\small
\begin{tabular}{rcccc}
\toprule
$m$ & $\hS_1\to \Ds$ & $\Ds\to\hS_1$ & $\hS_0\to \Ds$ & $\Ds\to\hS_0$\\\midrule
$-2$ & $(0,1,3,0)$ & $(0,3,1,0)$ & $(0,0,0,2)$ & $(\mathbf{2},0,0,0)$\\
$-1$ & $(0,0,2,0)$ & $(0,2,0,0)$ & $(0,1,0,1)$ & $(\mathbf{1},0,1,0)$\\
$0$ & $(\mathbf{1},0,1,0)$ & $(0,1,0,1)$ & $(0,2,0,0)$ & $(0,0,2,0)$\\
$1$ & $(\mathbf{2},0,0,0)$ & $(0,0,0,2)$ & $(0,3,1,0)$ & $(0,1,3,0)$\\
$2$ & $(\mathbf{3},1,0,0)$ & $(0,0,1,3)$ & $(0,4,2,0)$ & $(0,2,4,0)$\\
\bottomrule
\end{tabular}
\caption{Mixed Ext groups between the fractional branes and $\Ds_m=i_*\cO_C(m)\boxtimes\cO_{\C_w}[1]$. Each entry lists $(\dim\Ext^0,\dim\Ext^1,\dim\Ext^2,\dim\Ext^3)$; a quiver description requires the first and last entries to vanish. Degree-zero classes are in bold.}
\label{tab:twists}
\end{table}
For $m\ge0$ the degree-zero class sits between $\hS_1$ and $\Ds$, while for $m\le-1$ it moves to $\Ds\to\hS_0$. As we show in \cref{app:twist}, it never disappears.

\subsection{A local Koszul check}
Near $p\in C$ we use coordinates $(x,y)$ with $C=\{y=0\}$, and let $R=\C[x,y]$ and $R_C=R/(y)$. The Koszul resolution of the point is
\[
0\to R\xrightarrow{(-y,x)^T}R^2\xrightarrow{(x,y)}R\to R/(x,y)\to0 .
\]
\begin{itemize}
\item Applying $\Hom_R(-,R_C)$ gives $R_C\xrightarrow{(x,0)^T}R_C^2\xrightarrow{(0,x)}R_C$. Since $x$ is injective on $R_C$, the cohomology is $H^0=0$ and $H^1=H^2=R_C/xR_C=\C$, so that $\Ext^1_Y(\cO_p,\cO_C)=\Ext^2_Y(\cO_p,\cO_C)=\C$.
\item In the reverse direction, $0\to R\xrightarrow yR\to R_C\to0$ gives $\Hom(\cO_C,\cO_p)=\Ext^1(\cO_C,\cO_p)=\C$.
\item For a point off $C$ all mixed groups vanish.
\end{itemize}
The mixed sector of a regular D2 with the D6 is therefore one pair of opposite chirals on $C$, and nothing off $C$, in agreement with the abelian GLSM of \cref{sec:benchmark}.

\subsection{Twists and derived cones}
\label{app:twist}
For $\Ds_{m,n}=i_*\cO_C(m)\boxtimes\cO_{\C_w}[n]$ with $m,n\in\Z$, the mixed complex with $\{\hS_1,\hS_0\}$ always contains a class of degree $\le0$ or $\ge3$, so that no twist or shift removes the degree-zero class. To see this, for $d\in\Z$ let $E(d)\subseteq\{0,1,2\}$ be the set of degrees $j$ in which $\Ext^j_Y(i_*\cO_C,i_*\cO_C(d))$ is nonzero. By the formula of \cref{app:ext}, $0\in E(d)$ iff $d\ge0$, $1\in E(d)$ iff $|d|\ge2$, and $2\in E(d)$ iff $d\le0$. With $\mathcal E_m=i_*\cO_C(m)$, the degrees of $\Ext^\bullet_Y(S_1,\mathcal E_m)$ form $E(m)$, while those of $\Ext^\bullet_Y(S_0,\mathcal E_m)$ form $1+E(m+1)$. By K\"unneth (\cref{app:ext}), a class of $Y$-degree $j$ gives degree $j+1-n$ in $\hS\to \Ds_{m,n}$, and by Serre duality on $Y$ its dual gives degree $2-j+n$ in $\Ds_{m,n}\to\hS$. Both lie in $\{1,2\}$ iff $j\in\{n,n+1\}$, so the mixed complex avoids degrees $\le0$ and $\ge3$ iff $E(m)\cup\big(1+E(m+1)\big)\subseteq\{n,n+1\}$. We now consider the two signs of $m$.
\begin{itemize}
\item If $m\ge0$, then $0\in E(m)$ and $1\in1+E(m+1)$ force $n=0$, but $2\in E(0)$ for $m=0$ and $2\in1+E(m+1)$ for $m\ge1$.
\item If $m\le-1$, then $2\in E(m)$ and $3\in1+E(m+1)$ force $n=2$, but $1\in1+E(0)$ for $m=-1$ and $1\in E(m)$ for $m\le-2$.
\end{itemize}
Hence the inclusion never holds. Finally, twisting the whole collection by a line bundle on $Y$ is an autoequivalence, and therefore changes nothing.
The shift of $\Ds$ is, in fact, not a free choice. The same computation for the regular D2, with $\Ext^\bullet_Y(\cO_p,\mathcal E_m)$ in degrees $1,2$ (\cref{app:ext}), gives mixed degrees $\{2-n,3-n\}$ and $\{n,n+1\}$, which lie in $\{1,2\}$ only for $n=1$. Thus $n=1$ is fixed by requiring the regular D2 and the D6 to be mutually BPS.

The underlying reason for the degree-zero class is that $\Ds$ and $S_1$ are built on the same sheaf $\mathcal E=i_*\cO_C$ of $Y$, whereas $S_0$ differs from it by a twist and a shift: $\chi_Y(S_1,\mathcal E)=-C\cdot C=+2$ while $\chi_Y(S_0,\mathcal E)=-2$. Moreover,
\begin{equation}\label{eq:cone}
\Cone(\hS_1\xrightarrow{\varepsilon}\Ds)\simeq i_*\cO_C\boxtimes\cO_{\C_w}(w_0)[1],
\end{equation}
which is the D6 with one unit of flux at $w_0$. Its class is $[\Ds]-[\hS_1]$, so it is the bound state of $\Ds$ with the anti-brane $\hS_1[1]$. The bound state of $\hS_1$ and $\Ds$ themselves, of class $[\Ds]+[\hS_1]$, is instead the cone on $P$,
\begin{equation}\label{eq:coneP}
\Cone(\Ds[-1]\xrightarrow{P}\hS_1)\simeq i_*\cO_C\boxtimes\cO_{\C_w}(-w_0)[1],
\end{equation}
namely the D6 carrying one unit of $S_1$ charge at $w_0$.

\section{Fractional constituents: spectrum, lift, levels and obstruction}
\label{app:fractionalweb}

In this appendix we compute the string spectrum between the D4 constituent and the D6, describe the M-theory lift of the fractional constituents, derive their Chern--Simons levels, and explain why they cannot be read as a Hanany--Witten quiver. Throughout we use the web of \cref{sec:twocircles} and the aligned point of \cref{sec:junction}.

\subsection{The parallel D4--D6 sector}
\label{sec:parallel}
\paragraph{String spectrum.} Let us look at the $\hS_1$--D6 strings directly. They have two ND directions, the same line bundle on $C$, and no relative flux. In the flat-space approximation along $C$, the NS zero-point energy is $-\tfrac12+\tfrac28=-\tfrac14$, so that with separation $\Delta r$
\begin{equation}\label{eq:S0D6spectrum}
\alpha'm^2_{\mathrm{ground}}=-\tfrac14+\Big(\frac{\Delta r}{2\pi\sqrt{\alpha'}}\Big)^2,\qquad \alpha'm^2_{\mathrm{vector}}=+\tfrac14+\Big(\frac{\Delta r}{2\pi\sqrt{\alpha'}}\Big)^2 .
\end{equation}
The lowest state is thus a scalar below the massless level, and its topological shadow is the degree-zero class $\varepsilon$, in line with the general statement that $\Ext^0$ and $\Ext^3$ between distinct branes signal tachyons~\cite{AspinwallMelnikov}.

The two orientations of this string condense to the cones \eqref{eq:cone} and \eqref{eq:coneP} of \cref{app:ext}, and which end point the physical pair reaches is fixed by the grading at the aligned point (\cref{sec:junction}). This is the familiar instability of a D$p$ inside a D$(p+2)$ with two ND directions, the setting of vortices in~\cite{HananyTong}, here without a Higgs phase on the D6 that would make the vortex BPS. The lightest state with a vector index is at the string scale.

\subsection{M-theory lift of the constituents and their Chern--Simons levels}
\label{sec:lens}
\paragraph{The lift.} For $r\neq0$ the preimage in $X_3$ of $E(r)\subset Y(r)$ is the $\chi$-circle bundle over $E(r)$ of degree $n(r)=t_C'(r)$, the RR flux through $E$. In terms of the web it is the torus $T^2_{\theta,\chi}$ over the horizontal segment at height $r$, with the two leg cycles collapsing at its ends; their determinant equals $n(r)$, which we have checked for $SU(N)_k$ with $N\le5$. The preimage is therefore the lens space $L_r\simeq L(|n(r)|,1)$, which for the conifold is a Hopf $S^3$, and:
\begin{itemize}
\item $\hS_1$ lifts to an M5 on $\R^{1,2}\times L_r$;
\item $\hS_0$ lifts to an M5 of opposite orientation on $\R^{1,2}\times L_r$, carrying one unit of M2 charge through its worldvolume flux.
\end{itemize}
Note that this is not a smooth M5 on $E\times S^1_\chi$, since the fibration is nontrivial and, as $r\to0$, the $\chi$ fiber collapses over $E$, which is the D6 locus.

\paragraph{Supersymmetry and stability.} $L_r$ is not Lagrangian, since $\omega|_{L_r}$ is the pull-back of the area form of $E(r)$. Hence the M5 is not special Lagrangian and shares no supercharge with the M2, in agreement with \eqref{eq:Zfrac}. Moreover, $L_r$ is null-homologous, as it bounds the region swept as $r\to0$. The M5 can therefore shrink onto the D6 locus, where it survives only as four-form flux $G_4=F\wedge\omega_{\mathrm{TN}}$ on the Taub--NUT core, with $\omega_{\mathrm{TN}}$ the normalizable harmonic two-form; this is the M-theory form of the dissolution \eqref{eq:coneP}. In this picture recombination is the annihilation of the two oppositely oriented M5-branes on the same $L_r$, which leaves the M2 charge. Charge conservation is, however, only a necessary condition; the vacuum is fixed by the stability statement below \eqref{eq:Zfrac}.

\paragraph{Levels of the constituents.} Let us consider the constituents at positions $\sigma_0$ ($\hS_0$, node~0) and $\sigma_1$ ($\hS_1$, node~1). Three derivations give the same Chern--Simons levels:
\begin{itemize}
\item IIA: integrating the Wess--Zumino term $\frac12\int C_1\wedge F\wedge F$ of a D4 over $E$, in the flux $\frac1{2\pi}\int_EF_2=n(r)$, gives level $n(r)$ for the D4, $-n(r)$ for the anti-D4, and no mixed term;
\item M-theory: the M5 on $L(|n|,1)$ gives the same result, and the IIA computation is its reduction along the fiber;
\item IIB: the $\hS_1$ segment ends on two legs with NS5 charge one and D5 charges $p_{\mathrm{L}},p_{\mathrm{R}}$, which gives level $p_{\mathrm{R}}-p_{\mathrm{L}}$~\cite{KOO,BHKK,GaiottoWitten}. For the web this difference is $n(r)$ (checked for $SU(N)_k$, $N\le5$), while $\hS_0$ has the opposite orientation.
\end{itemize}
With $n(r)=k+N\sgn r$ we thus find
\begin{equation}\label{eq:pernode}
k_{00}^{\mathrm{eff}}=-n(\sigma_0),\qquad k_{11}^{\mathrm{eff}}=n(\sigma_1),\qquad k_{01}^{\mathrm{eff}}=0 .
\end{equation}

As shown in \cref{sec:pernodeframed}, the framed theory reproduces \eqref{eq:pernode} under the condition stated there.

\subsection{An obstruction to a brane-derived fractional quiver}
\label{sec:obstruction}
In the IIB frame, a Hanany--Witten reading~\cite{HananyWitten} of $U(1)_0\times U(1)_1$ as two D3 segments along $S^1_y$ between the NS5 images requires the images to sit at different points of $S^1_y$, i.e.\ $b\notin\Z$. As shown in \cref{sec:junction}, however, $b\notin\Z$ tilts the D5 edge for every bundle and breaks the supersymmetry shared with the mobile D3. For $b\in\Z$, on the other hand, the node-1 segment along $S^1_y$ has zero length, and $\hS_1$ is instead the segment along $x^9$ parallel to the D5 edge. Hence no supersymmetric IIB configuration with the BPS wrapped D6 realizes the fractional quiver as a weakly coupled Hanany--Witten quiver.
Since three-dimensional gauge couplings are irrelevant, with $g_i^{-2}\propto|Z(\hS_i)|$, this does not invalidate the quiver as an ultraviolet description of the infrared theory, and it is consistent with the GLSM status of \cref{sec:framedstatus}. It does, however, explain why a Lagrangian built only from fields visible in a Hanany--Witten picture fails: the $\hS_1$--D6 sector of \cref{sec:mechanism} is the parallel D3--D5 pair, not a Hanany--Witten sector.

\paragraph{The fractional interval under S-duality.} After $S$, the $\hS_1$ segment ends on a D5, the image of an NS5 leg, and on a $(-1,1)$ leg. The D5 end gives Dirichlet boundary conditions for the bulk gauge field, which removes the usual constant gauge mode on the interval. A three-dimensional description of this interval requires the boundary condition at the other end, together with any boundary degrees of freedom. In the three-dimensional $SL(2,\Z)$ action, $S$ gauges a background $U(1)$ and $T$ shifts a background Chern--Simons coupling~\cite{WittenSL2Z}. Whether the reduced fractional interval accounts for a background contact term, and with which coefficient, requires a separate calculation.

\section{A toric check of the slope formula}
\label{app:polytope}
In this appendix we show that the jump formula \eqref{eq:jumpNF} holds for every toric CY$_3$ with a vertical circle. We write the rays as $v_i=(a_i,b_i,1)$, the moment polytope as $\mathcal P=\{y:\langle v_i,y\rangle\ge-\lambda_i\}$, and the circle as $u=(0,1,0)$. The slice $\langle u,y\rangle=r$ is then the moment polygon of $Y(r)$:
\[
y_3\;\ge\;\max_a\big(c_a(r)-a\,y_1\big),\qquad c_a(r)=\max_{i\in\text{column }a}\big(-\lambda_i-b_i\,r\big).
\]
The edge with normal $(a,\cdot)$ is the curve $\PP^1_a$ of the ALE fiber, and its lattice length, i.e.\ its area in units of $2\pi$, is
\begin{equation}\label{eq:polylength}
t_a(r)=2c_a(r)-c_{a-1}(r)-c_{a+1}(r).
\end{equation}
Let $h_a=b_{\max}(a)-b_{\min}(a)$ be the number of vertical edges in column $a$, i.e.\ the number of D6-branes, and $m_a=\frac12(b_{\max}(a)+b_{\min}(a))$ the mid-height. As $r\to\pm\infty$ one has $c_a'\to-b_{\min}(a)$ and $-b_{\max}(a)$ respectively, independently of the K\"ahler parameters $\lambda$. Therefore
\begin{gather}
t_a'(+\infty)-t_a'(-\infty)=2h_a-h_{a-1}-h_{a+1}=(C\cdot N-F)_a ,\label{eq:polyjump}\\
\tfrac12\big(t_a'(+\infty)+t_a'(-\infty)\big)=m_{a-1}-2m_a+m_{a+1}.\label{eq:polyavg}
\end{gather}
Let us label the columns by $a=0,\dots,K$, so that the interior columns $a=1,\dots,K-1$ are the nodes of $A_{K-1}$. The interior columns give $N_a=h_a$, while the end columns give $F$: $F_1=h_0$ and $F_{K-1}=h_K$.

This has the following consequences:
\begin{itemize}
\item The total jump is orientation-independent and confirms \eqref{eq:jumpNF} in general.
\item The average slope flips sign with $u\to-u$.
\item The average slope lies in $\Z+\frac12(C\cdot N-F)_a$, which is the half-integrality of the pre-shifted levels.
\item For $SU(N)_k$ with $u=(0,1,0)$, the average slope is $(N+1-k_l)-N+(N+1-k_r)=k_5$, in the opposite orientation to \eqref{eq:tSUNk}.
\end{itemize}
We have checked these statements numerically from the exact polygon (\texttt{a1-verify.py}) for:
\begin{itemize}
\item all $SU(N)_k$ with $N\le4$;
\item an $A_2$ example with $N=(2,1)$, $F=(1,0)$;
\item an $A_3$ example with $N=(2,2,1)$, $F=(1,0,0)$, whose average slopes are half-integral;
\item an $SU(2)\times SU(2)$ example.
\end{itemize}

\paragraph{When is a reduction a D6 configuration?} The fixed loci of $u$ are the torus-invariant curves whose cone contains $u$, i.e.\ the vertical edges of the triangulation. A vertical edge of lattice length one gives a smooth fixed locus with weights $(+1,-1)$, that is, a single D6. Longer vertical edges, or several columns over one projected point, are the cases that need the more careful treatment of~\cite[\S3.3]{CDS}, which we have not reproduced. All examples in this paper have unit vertical edges.

\section*{Acknowledgments}
I thank Andr\'es Collinucci for discussions, for introducing me to the problem, and for collaboration in the early stages of the project. AI tools were used for improving the language of the manuscript, as well as for generating figures and checking numerical computations. This work is supported by the Czech Science Foundation GA\v{C}R through the grant ``On and Off-shell Superspace Representations'' (GA26-23375S).

\phantomsection

\end{document}